\documentclass[fleqn,usenatbib]{mnras}

\usepackage{newtxtext,newtxmath}

\usepackage[T1]{fontenc}

\usepackage{subcaption}

\DeclareRobustCommand{\VAN}[3]{#2}
\let\VANthebibliography\thebibliography
\def\thebibliography{\DeclareRobustCommand{\VAN}[3]{##3}\VANthebibliography}

\usepackage{graphicx}	
\usepackage{amsmath}	
\usepackage{soul} 
\usepackage{orcidlink}
\usepackage{lastpage}

\title[Mass-Metallicity Relation scatter emergence]{EDGE: The emergence of the plateau and scatter in the stellar mass-metallicity relation}

\author[Chaturvedi et al.]{Astha~Chaturvedi\,\orcidlink{0000-0001-5143-1255}$^{1}$\thanks{E-mail: aa07223@surrey.ac.uk},
Justin I. Read\,\orcidlink{0000-0002-1164-9302}$^{1}$,
Ethan Taylor\,\orcidlink{0000-0003-3127-092X}$^{1,7}$,
N. E. D. Noël\,\orcidlink{0000-0002-8282-469X} $^{1}$,
A.~M.~Senkevich\,\orcidlink{0009-0004-5519-0929}$^{1}$,
\newauthor
D.~Erkal\,\orcidlink{0000-0002-8448-5505}$^{1}$,
Stacy Y. Kim\,\orcidlink{0000-0001-7052-6647}$^{6}$,
Oscar Agertz\,\orcidlink{0000-0002-4287-1088}$^{2}$,
Emily I. Gray\,$^{1}$,
Martin P. Rey\,\orcidlink{0000-0002-1515-995X}$^{3}$,
Oliver Newton \,\orcidlink{0000-0002-2769-9507}$^{1}$,
\newauthor
Matthew D.A. Orkney \,\orcidlink{0000-0002-8151-8498}$^{4,5}$,
Andrew Pontzen \,\orcidlink{0000-0001-9546-3849}$^{7}$,
Eric P. Andersson \,\orcidlink{0000-0003-3479-4606}$^{9}$,
Corentin Cadiou \,\orcidlink{0000-0003-2285-0332}$^{8}$ 
\\
$^{1}$Department of Physics, University of Surrey, Guildford GU2 7XH, UK\\
$^{2}$Lund Observatory, Division of Astrophysics, Department of Physics, Lund University, Box 118, SE-221 00 Lund, Sweden\\
$^{3}$ Department of Physics, University of Bath, Claverton Down, Bath BA2 7AY, UK\\
$^{4}$ Institut d'Estudis Espacials de Catalunya (IEEC), E-08034 Barcelona, Spain\\
$^{5}$Institut de Ci\`{e}ncies del Cosmos (ICCUB), Universitat de Barcelona, Mart\'{i} i Franqu\`{e}s 1, E-08028 Barcelona, Spain \\
$^{6}$Carnegie Observatories, 813 Santa Barbara Street, Pasadena, CA 91101, USA \\
$^{7}$Institute for Computational Cosmology, Department of Physics, Durham University, DH1 3LE, Durham, UK\\
$^{8}$Institut d’Astrophysique de Paris, CNRS and Sorbonne Universit\`{e}, UMR 7095, 98 bis Boulevard Arago, F-75014 Paris, France \\
$^{9}$Department of Astrophysics, American Museum of Natural History, 200 Central Park West, New York, NY 10024, USA}

\date{Accepted 2026 November 9. Received 2026 November 9; in original form 2026 April 27}

\pubyear{\the\year{}}

\begin{document}
\label{firstpage}
\pagerange{\pageref{firstpage}--\pageref{LastPage}}
\maketitle

\begin{abstract}
Below $M_{*}\sim10^5\ \mathrm{M_\odot}$, dwarf galaxy satellites of the  Milky Way depart from the canonical stellar mass--metallicity relation, producing a `plateau' with markedly increased scatter. The origin of this feature is unresolved. We use data for Local Group dwarfs and the high-resolution radiation--hydrodynamical EDGE2 (Engineering Dwarfs at Galaxy formation's Edge 2) simulations to explore the origins of the plateau. We find that strong tidal stripping can displace dwarfs (producing clear outliers) but is rare and insufficient to explain the full plateau population. Instead, we find isolated EDGE2 dwarfs naturally develop a large intrinsic scatter at low stellar mass ($M_{*}\lesssim10^5\ \mathrm{M_\odot}$) driven by three coupled processes: (i) variations in central dark-matter density that set early star-formation and enrichment rates, (ii) merger-driven dilution that temporarily lowers the stellar mass-weighted metallicity and (iii) metal retention due to confinement in dense filamentary circumgalactic environments. For isolated dwarfs, rapid self-enrichment to $\langle{\rm [Fe/H]}\rangle \sim-3$ within $\lesssim100$\,Myr sets the plateau's metallicity floor. For satellite dwarfs, it is set by pre-enrichment from a nearby larger galaxy. Consequently, the faintest isolated Ultra Faint Dwarfs (UFDs), if quenched before this rapid self-enrichment, could be observed at lower metallicities than satellite UFDs. Early quenching (by reionisation for the lowest-mass systems or by infall for larger dwarfs) freezes galaxies at different enrichment stages, naturally reproducing the plateau scatter, without any additional physics. Our results imply that the plateau is an imprint of early dwarf formation and should be present in all environments.
\end{abstract}



\section{Introduction}
The stellar mass--metallicity relation (SMZR) is a tight correlation between the stellar mass, $M_*$ (or equivalently $V$-band magnitude $M_V$), and the mean metallicity, $\langle{\rm [Fe/H]}\rangle$\footnote{we use [Fe/H] to signify the stellar metallicity and $\langle{\rm [Fe/H]}\rangle$ to signify the mean stellar metallicity throughout this work.}, of dwarf galaxies. It holds over a wide range of stellar mass, with a small scatter of $\sim 0.15-0.25$\,dex (see e.g. \citealt{Kirby_2013,Simon2019,simon2007kinematics,maiolino2019re}). However, below $M_* \sim 10^5$\,M$_\odot$, the SMZR appears to reach a `plateau' with increasing scatter (\citealt{Simon2019,fu2023metallicity}), at least for Milky Way (MW) satellites. Galaxies with $M_* \sim 10^4$\,M$_\odot$ have been found with $\langle{\rm [Fe/H]}\rangle$ in the range $-3$ to $-2$, which currently remains unexplained. Understanding this relationship is important as it has been shown to be a key probe of galaxy formation physics (\citealt{kravtsov2003origin,saitoh2008toward,Readb,agertz2020edge,EDGE2Imf}), sensitive to both the metal yields of stars (\citealt{koppen2007possible,EDGE2Imf,Imfkorea,10.1093/mnras/staf1058}) and the strength of stellar feedback processes \citep{agertz2020edge,10.1093/mnras/staf1058}. 

Current state-of-the art simulations of galaxy formation have been able to broadly reproduce the SMZR at higher stellar masses ($M_* > 10^5$\,M$_\odot$), but the plateau at low stellar mass has been more elusive. Most models to date predict a continued decline in metallicity with decreasing stellar mass, with little scatter \citep{maccio2017edge,revaz2018pushing,wheeler2019therefore,agertz2020edge,applebaum2021ultrafaint,jeon2021role,sanati2023much,azartash2024feedback,go2025understanding}. \citet{grand2021determining} did find growing scatter at low stellar mass, however the scatter was most significant near their numerical resolution limit, leaving open the question as to its origins and whether the scatter is fully physical. \citet{agertz2020edge} used high resolution simulations from the EDGE project ($\sim 3$\,pc spatial resolution) to model a single low mass dwarf galaxy, showing that radiative transfer plays a crucial role in shaping the low mass SMZR. However, with a single dwarf they could not address the scatter in the SMZR. \citet{10.1093/mnras/staf1058} studied multiple dwarfs drawn from the EDGE and EDGE2 simulation suites at the same resolution as \citet{agertz2020edge}. With multiple dwarfs, they had the statistics to address scatter in the SMZR, but their sample of dwarfs only just reached the upper stellar mass extremity of the plateau region. In this paper, we extend \citet{10.1093/mnras/staf1058} to lower stellar masses to explore the origins of scatter in the plateau region. We achieve this, using the same EDGE2 simulations as were first presented in \citet{10.1093/mnras/staf1058}, by studying the time evolution of EDGE2 dwarfs in the SMZR plane, and by studying lower mass companion dwarf galaxies, so-called `dwarfs-of-dwarfs'.

Numerous theories have sought to explain the SMZR plateau. Firstly, several authors have suggested that the plateau arises from additional enrichment from the metal-free population of the first generation of stars (Population III or Pop III stars; \citealt{wheeler2019therefore, jeon2021role}). Although Pop~III stars are expected to be short-lived and are not directly observable at low redshift, their nucleosynthetic products can persist as chemical fossils in subsequent generations of long-lived stars. \citet{sanati2023much} explored this idea in detail, showing that, while the inclusion of Pop~III stars with masses below 140 M$_\odot$ leads to an overall increase in metallicity, it does not introduce scatter; dwarfs with $\langle{\rm [Fe/H]}\rangle \sim -2$ and $M_* < 10^3$\,M$_\odot$ remain unexplained. In contrast, the MEGATRON simulations by \citet{rey2025megatron} found that PISNe can produce a metallicity floor in ultra-faint dwarf (hereafter, UFD) galaxies. This difference arises primarily from the distinct environments in which Pop~III stars form: in the \cite{sanati2023much} models, PISNe explode in shallow mini haloes ($M_{\rm halo}\lesssim10^6$ M$_\odot$) and efficiently expel their metals, whereas in MEGATRON, Pop~III stars form within more massive atomic-cooling haloes ($M_{\rm halo}\sim10^7$ M$_\odot$) capable of retaining at least some of the ejecta. Combined with a top-heavy Pop~III stellar Initial Mass Function (IMF) and self-consistent radiative feedback, these conditions enable PISNe to enrich the surrounding gas and naturally reproduce the high metallicity end of the plateau at $\langle{\rm [Fe/H]}\rangle  \simeq-2.5$. However, as no Pop III candidate has been discovered so far, their IMF and yields remain highly uncertain \citep{glover2025first,fujimoto2025glimpse}. Furthermore, while Pop III stars can reproduce the plateau to higher $\langle{\rm [Fe/H]}\rangle$, at low $M_*$, it is not clear if they can produce sufficient scatter to explain both the low and high $\langle{\rm [Fe/H]}\rangle$ extremities of the plateau region \citep{rey2025megatron}.

A second explanation for the plateau is a top-heavy IMF in low mass dwarfs. There is some motivation for this from star count data in UFDs (\citealt[]{geha13,gennaro18}, but see \citealt{filion24}) and from theoretical arguments \citep[e.g.][]{chabrier2003galactic}. \cite{EDGE2Imf} explored this by implementing a metallicity dependent IMF in the EDGE simulations of low mass dwarf galaxies. They found that a top-heavy IMF produces more metals per unit stellar mass, while suppressing the total stellar mass overall. This leads to low-mass ($M_{*} \sim 10^3 M_\odot$), enriched ($\langle{\rm [Fe/H]}\rangle$ $ \sim -2$), field dwarf galaxies, consistent with the SMZR plateau. But it remains to be seen if such models can simultaneously explain galaxies with low $M_*$ and low $\langle{\rm [Fe/H]}\rangle$ that are also observed in the plateau region.

Given that none of the proposed solutions are entirely satisfactory, other authors have explored environment-related explanations for the SMZR plateau. \cite{wheeler2019therefore} suggested that the scatter could owe to `pollution' -- pre-enrichment from a nearby massive host galaxy such as the MW or M31. However, no detailed theoretical study to date has shown that this can work in detail. \cite{2011ApJ...741...18B} proposed that tidal stripping could be responsible. Tides will remove stars from low mass dwarf galaxies on plunging orbits, thereby injecting scatter into the SMZR. However, given the apparently tidally benign orbits of most of the MW dwarfs \citep[e.g.][]{pace2022proper}, it is not clear whether this idea can explain all of the SMZR plateau. This has recently been revisited by \cite{riley2025auriga}. They focus on more massive dwarfs than we consider in this study ($M_* > 10^5$\,M$_\odot$), confirming that tides move galaxies towards lower stellar mass in the SMZR and higher metallicities if there are strong, negative, metallicity gradients. However, they found that weak tides induce little scatter, suggesting that strong tides are necessary if tides are to play an important role in shaping the SMZR.

In this paper, we use data for nearby dwarf satellites of the Milky Way \citep{pace2024local} and the state-of-the-art suite of radiation-hydrodynamical simulations of dwarf galaxies -- Engineering Dwarfs at Galaxy formation’s Edge 2 \citep[EDGE2;][]{10.1093/mnras/staf1058} to explore the origins of the plateau in the SMZR. We consider the following effects: tidal stripping, quenching, merger induced dilution, pollution, and confinement, each of which we carefully define in \S\ref{section:methods_definitions}.

This paper is organized as follows. In \S\ref{section:methods_definitions}, we briefly review each of the effects we consider in this work that could drive scatter in the SMZR. In \S\ref{sec:method}, we describe the EDGE2 simulations and our simulation analysis pipeline. In \S\ref{sec:results}, we present our results. In \S\ref{section:results/tides}, we consider whether tides can explain the SMZR in the Milky Way, using the latest data constraints \citep{pace2024local}. In \S\ref{section:results/quench}, we study how our simulated EDGE2 dwarfs move through the SMZR as a function of time, the stochasticity in the SMZR trajectories and whether quenching can explain the plateau. In \S\ref{sec:smzrscat}, we study  whether density and dilution can explain the plateau. In \S\ref{section:dwarfs-of-dwarfs}, we study satellite `dwarfs-of-dwarfs' in EDGE2 to see if pollution, confinement or tides can explain or contribute to the plateau. Finally, in \S\ref{section:discussion} and \S\ref{section:conclusions} we discuss our results in the context of prior work and present our conclusions.

\section{A brief review of effects that could drive scatter in the SMZR}\label{section:methods_definitions}

To contextualize our results, we provide a brief overview of the effects that could contribute to a plateau in the SMZR. These are categorized into five primary mechanisms: (i) tidal stripping of stellar mass; (ii) quenching of star formation; (iii) stellar metallicity dilution driven by mergers; (iv) chemical pollution; and (v) confinement of metal-rich outflows. Each of these processes is discussed below in relation to its impact on the chemical evolution of dwarf galaxies.

{\it Tidal stripping} occurs when dark matter, stars and gas are stripped from satellite dwarf galaxies by a larger host galaxy \citep[e.g.][]{read06tides}. If the tidal radius is comparable to the half light radius of the stars, visible material will be stripped leading to the formation of tidal tails. This causes dwarfs to shift leftward in the SMZR as they lose stellar mass and upwards if they have strong negative metallicity gradients. (Such outwardly falling metallicities are both observed and theoretically predicted in isolated dwarf galaxies; e.g. \citealt{zhang12,goater24,riley2025auriga}.). Tidal stripping will naturally lead to increased scatter in the SMZR relation \citep{2011ApJ...741...18B,nichols2014gravitational,janz2016aimss,frings2017edge,2018RNAAS...2....6E}.

{\it Quenching} is the shutting down of star formation by either internal or external processes. For the lowest mass dwarfs ($M_* \lesssim 10^5$\,M$_\odot$), quenching is primarily caused by reionisation \citep[e.g.][]{bovill2009pre,brown2014quenching,weisz2015star,agertz2020edge,savino2023hubble}. Dwarfs can also quench on infall to a larger host galaxy via ram pressure stripping of their interstellar medium (ISM). Many of the more massive MW `classical dwarfs' likely had their star formation shut down in this way (e.g. \citealt{1972ApJ...176....1G,larson1990galaxy,grcevich2009h,mcconnachie2012observed,gatto2013unveiling,brown2014quenching,simpson2018quenching}). In this paper, we define simulated dwarfs as quenched if their star formation rate drops to zero and does not resume\footnote{Note that this does not preclude star formation starting up again at some time in the future \citep[e.g.][]{rey2020edge}.} by redshift $z=0$. By this definition, quenching `freezes in' a galaxy's location in the SMZR plane. If dwarf galaxies evolve along a tight SMZR over time, then this quenching will not induce scatter and will not, therefore, explain the plateau. However, if dwarf galaxy SMZR trajectories show significant scatter at early times (i.e. at low stellar mass), then this scatter can be `frozen in' by early quenching, contributing to the plateau. We discuss several mechanisms, next, that can explain why we might expect SMZR trajectories at low $M_*$ to be particularly stochastic.

{\it Merger-induced dilution.} 
The mass-weighted mean stellar metallicity of a dwarf galaxy\footnote{See \S\ref{section:results/quench} for a formal definition.} can decrease following a merger if the interaction triggers the formation of a substantial population of stars from comparatively metal-poor gas, or if a substantial population of metal-poor stars are accreted in the merger. This has been shown to occur both theoretically (e.g. \citealt{revaz2018pushing,bustamante2018merger}) and observationally \citep[e.g.,][]{gronnow2015merging}. Since mergers are fundamentally a stochastic process, the effect will induce scatter in the SMZR. And, since $\langle{\rm [Fe/H]}\rangle$ is averaged over all stellar mass, new low metallicity star formation is much more likely to impact $\langle{\rm [Fe/H]}\rangle$ at low $M_*$ than at high $M_*$. As such, this is a promising source of scatter that could explain the plateau.

{\it Pollution} occurs when a dwarf galaxy is enriched by metal rich gas outflows from a nearby, larger, host galaxy \citep[e.g.][]{jeon2017connecting,wheeler2019therefore,2026A&A...712A..99B}. This can explain the low metallicity floor of the plateau and cause dwarfs to start out at different metallicities, inducing scatter. This will primarily impact low stellar mass systems since they are more likely to be satellites. If pollution is the key driver of the plateau, then the plateau will depend on {\it environment}, with isolated dwarfs showing a lower metallicity floor and weaker scatter.

{\it Confinement} occurs when the circumgalactic medium (CGM) around a dwarf partially or fully prevents the escape of metals. This leads to more rapid enrichment that will induce scatter in the SMZR \citep[e.g.][]{bian2025two,williamson2018chemodynamics}. This has been discussed in the literature before, albeit not necessarily using the same nomenclature. For example, in the context of star formation in gas clouds in discs, where metals trapped by the gas cloud drive more rapid enrichment \citep[e.g.][]{clarke2019imprint,renaud2021vintergatan}. The efficiency of confinement is inherently mass-dependent. The shallow potential wells of dwarf galaxies allow metals to escape easily unless an external medium -- such as a gas filament in the cosmic web -- provides sufficient pressure to confine the outflow. Such conditions are possible only in the early Universe when $M_*$ is low. At higher masses, galaxies are increasingly able to retain metals due to their deeper gravitational potential wells, and confinement becomes increasingly less important. Hence, as with the other mechanisms, above, confinement is more likely to contribute to scatter in the low-mass plateau region than over the whole SMZR.

\section{Method}\label{sec:method}

\subsection{The EDGE2 simulation suite}

In this work we use EDGE2, a suite of cosmological radiation hydrodynamical zoom-in simulations of dwarf galaxies evolved to \(z=0\), spanning halo masses \(10^{9} < M_{200}(z=0)/{\rm M}_\odot < 10^{10}\) and stellar masses \(10^{4} < M_{*}(z=0)/{\rm M}_\odot < 10^{8}\). This suite uses an updated galaxy formation model compared to the original EDGE suite \citep{agertz2020edge}. A detailed description of the updated physics is provided in \citet{10.1093/mnras/staf1058}.  Below, we describe key elements of the physics included in the EDGE2 galaxy formation model that are relevant for this work.

The EDGE2 simulations were initialised following the setup described in \citet{10.1093/mnras/staf1058}, using zoom-in cosmological initial conditions constructed with the {\tt GenetIC} software \citep[][]{roth2016genetically,rey2018quadratic,rey2019edge,rey2020edge,cadiou2021angular,stopyra2021genetic,pontzen2021edge,gray2025edge} -- we refer the reader to \citet{10.1093/mnras/staf1058} for full details. The simulations achieve a dark matter particle mass in their highest resolution region (within 5 virial radii at $z=0$ of the central dwarf galaxy) of $(m_{\mathrm{DM}} \approx 950$ M$_{\odot}$), star particle birth masses of $(m_{*} \approx 300$ M$_{\odot}$), and a maximum spatial resolution of \(\Delta x \approx 3~\mathrm{pc}\).

The simulations were evolved with the adaptive mesh refinement radiation hydrodynamics code {\tt RAMSES-RT} \citep{teyssier2002cosmological,rosdahl2013ramses}, which self-consistently follows the coupled evolution of dark matter, gas, stars, and radiation.\footnote{\url{https://ramses-organisation.readthedocs.io/en/latest/}.}

\subsubsection{Star formation} 
Star formation is implemented using a Schmidt-like prescription in which the local star formation rate density scales with the gas density as
\begin{equation}
    \dot{\rho_*} = \epsilon_{\mathrm{ff}}\,\frac{\rho_g}{t_{\mathrm{ff}}},
\end{equation}
where \(\epsilon_{\mathrm{ff}} = 0.1\) is the efficiency per free-fall time. Star formation occurs only in cold (\(T_g < 1000~\mathrm{K}\)) and dense (\(\rho_g > 300\,m_H\,\mathrm{cm^{-3}}\)) gas, where $\rho_g$ and $T_g$ are the gas density and temperature respectively and $m_H$ is the mass of hydrogen atom. New star particles are created stochastically using a Poisson sampling scheme, producing particles with typical masses of $(m_{*} \approx 300$ M$_\odot$). Each star particle represents a simple stellar population with a Kroupa IMF, \citep{kroupa2001variation}, which sets the total feedback budget in terms of mass, momentum, energy, and enriched material released over time.

\subsubsection{Stellar feedback} 
A key strength of EDGE2 lies in its explicit and physically motivated treatment of stellar feedback. The simulations include energy, momentum, and metal injection from four main channels:
\begin{itemize}
    \item Fast winds from massive O/B stars and slow winds from asymptotic giant branch (AGB) stars;
    \item Core-collapse supernovae (CCSNe) from stars with initial masses $(8 \leq M$/M$_\odot$ $\leq 30$), with more massive stars collapsing directly to black holes without energy release;
    \item Type~Ia supernovae (SNe~Ia) following a delay-time distribution from \citet{maoz2012delay} and yields from \citet{seitenzahl2013three};
    \item Radiative feedback from young stars through photo-ionization and photo-heating.
\end{itemize}

Supernovae are modeled as discrete explosions whose timing is set by the main-sequence lifetimes of their progenitors \citet{raiteri1996simulations}. At each timestep, the expected number of explosions within a stellar particle is computed from the IMF and randomly sampled via a Poisson process to ensure discrete events \citep{agertz2020edge}. Each resolved supernova injects \(10^{51}\,\mathrm{erg}\) of thermal energy when its cooling radius is resolved by at least six resolution elements, enabling the full Sedov–Taylor phase to be captured directly in the hydrodynamics. When unresolved, momentum injection is applied following \citet{kim2015momentum}. Over 90\% of CCSNe and 60\% of SNe~Ia are resolved by more than $\sim$60 and $\sim$200 resolution elements, respectively, thereby reducing uncertainties associated with subgrid SN feedback modelling (see Appendix B of \citet{10.1093/mnras/staf1058} for more details).

Stellar winds from O/B stars ($M>8$ M$_\odot$) and AGB stars $(0.5 < M$/M$_\odot < 8$) inject mass, metals, and momentum continuously according to the metallicity dependent mass-loss prescriptions of \citet{agertz2013toward}. Although they contribute a smaller fraction of the total energy budget at the low metallicities typical of dwarf galaxies, these winds are critical for pre-processing the ISM before supernova explosions.

Radiative feedback, computed within {\tt RAMSES-RT}, propagates ionizing photons from stellar particles according to their age- and metallicity dependent spectral energy distributions from \citet{bruzual2003stellar}. This radiation heats and ionizes gas in and around star-forming regions, suppressing further star formation until subsequent supernovae clear the remaining gas. The interplay between photo-heating and mechanical feedback regulates the clustering of star formation and prevents excessively strong outflows in low-mass dwarfs \citep{agertz2020edge,10.1093/mnras/staf1058}. 

\subsubsection{Chemical enrichment}

Non-equilibrium primordial and molecular chemistry are included following \citet{rosdahl2013ramses} and \citet{nickerson2018simple}. The adopted nucleosynthetic yields are drawn from \textsc{NuGrid} models for CCSNe, O/B-star winds, and AGB winds \citep{pignatari2016nugrid,ritter2018nugrid}, and from \citet{seitenzahl2013three} for SNe~Ia. The chemical network tracks eight individual elements: C, N, O, Mg, Al, Si, Fe, and Eu. CCSNe and SNe~Ia are the dominant channels for producing Fe.

\subsubsection{Primordial enrichment} 
\label{subsection:Primordial enrichment}
To account for uncertain Pop~III enrichment, EDGE2 assumes an initial oxygen metallicity floor of \(Z_{\mathrm{O}} = 10^{-3}Z_\odot\), while all other elements start with zero abundance. Subsequent enrichment then proceeds self-consistently through the feedback channels described above. For a complete description of the numerical implementation, subgrid physics, and a sensitivity study of the EDGE2 subgrid model choices, we refer the reader to \citet{10.1093/mnras/staf1058}.

During this work we identified two thermochemical initialisation errors in the original EDGE2 simulations, which produced an artificially cold, molecular hydrogen-dominated intergalactic medium at the beginning of the simulations. Together, they
altered the timing of the first episode of star formation and artificially strengthened radiative heating, delaying subsequent star formation.
We re-simulated haloes Halo1445\_E2 and Halo1459\_E2 and compare them with their original EDGE2 versions in Appendix~\ref{app:edge2_initialisation}, and find that the results we report in Section~\ref{sec:results} based on the original EDGE2 simulations are unaffected. A complete description of the thermochemical initialisation errors and their effect on other results derived from the EDGE2 suite will be provided in separate errata to relevant papers.

\subsection{Selecting haloes}
The \texttt{AdaptaHOP} \footnote{\url{http://www.projet-horizon.fr/article277.html}.} halo and subhalo finder (\citealt{aubert2004origin,tweed2009building}) was used to process the EDGE2 simulations, where dark matter structures with more than 100 particles were retained. Dark matter halo centers were found using the shrinking-sphere method, as described by \cite{power2003inner}. We analyze our simulations using \texttt{pynbody} \footnote{\url{https://github.com/pynbody/pynbody}.} \cite{pontzen2013pynbody} for extracting key galaxy properties (e.g. half-light and virial radii) and \texttt{tangos} \footnote{\url{https://github.com/pynbody/tangos}.} \cite{pontzen2018tangos} for organizing these results into databases that track galaxy evolution properties across snapshots.

\subsubsection{Main haloes}
\label{section:main haloes}
We start by analysing only isolated  haloes, defined as having no neighboring galaxies more massive than them within 5$r_{200}$, where $r_{200}$ is the radius enclosing 200 times the critical density of the Universe -- the virial radius. These haloes are analysed at $z=0$ and have halo masses in the range $M_{200}= 10^9 - 10^{10}$ M$_\odot$. We include the following EDGE2 isolated dwarfs which are labelled as `Halo' followed by a number, with `E2' to indicate that EDGE2 subgrid physics was used: Halo1445\_E2, Halo1459\_E2, Halo600\_E2,Halo605\_E2, Halo624\_E2, Halo383\_Massive\_E2, Halo261\_E2 and Halo339\_E2. The boundary of the main haloes is taken to be $r_{200}$. For each halo, we select stellar particles within $r_{200}$ at $z=0$, applying a minimum iron mass fraction of $10^{-10}$, approximately corresponding to $[\rm{Fe/H}]>-7$.\footnote{As our simulations start with a zero iron floor, this cut aims to remove the first generation stars whose abundances will be impacted by uncertain Pop III physics, measured within $r_{200}$ at redshift $z = 0$. The main haloes all have more than five stellar particles with metallicities $\rm[Fe/H]>-7$, measured within $r_{200}$ at $z=0$ (also see \S\ref{section:results/quench}).}

\subsubsection{Dwarfs-of-Dwarfs}
\begin{table*}
\centering
\caption{Summary of dark matter and stellar properties of the simulated EDGE2 main haloes and subhaloes used in this study. All quantities are reported at $z=0$, except for $M_{200}$ and $r_{200}$ of subhaloes, which corresponds to the pre-infall value. For subhaloes, the $M_*$ and $\langle[\mathrm{Fe/H}]\rangle$ are measured within $r_{\mathrm{max}}$, as discussed in the text. In all cases, the mean dark matter density ($\langle \rho_{\mathrm{DM}} \rangle$) is averaged over 30--150\,pc just prior to the first star formation that occurs above the metallicity cut [Fe/H]$ >-7$ (c.f. Fig. \ref{fig:c_feh_density_grid}). The columns are, in order:  Object, Type (main halo or subhalo), $M_{200}$ [$M_{\odot}$], $M_*$ [$M_{\odot}$], $\langle[\mathrm{Fe/H}]\rangle$, $r_{200}$ [kpc], dark matter mass within $r_{\mathrm{max}}$, $M_{\mathrm{DM}}(r_{\mathrm{max}})$ [$M_{\odot}$], mean dark matter density $\langle \rho_{\mathrm{DM}} \rangle$ [$M_{\odot}\,\mathrm{kpc}^{-3}$], projected 2D half-light radius $r_{\mathrm{half}}$ [kpc], and line-of-sight stellar velocity dispersion $\sigma_{\mathrm{v}}$ [km\,s$^{-1}$].}
\label{tab:halo_properties}
\begin{tabular}{l l c c c c c c c c}
\hline
\hline


Object & Type 
& $M_{200}$ 
& $M_*$ 
& $\langle[\mathrm{Fe/H}]\rangle$
& $r_{200}$
& $M_{\mathrm{DM}}(r_{\mathrm{max}})$
& $\langle \rho_{\mathrm{DM}} \rangle$ 
& $r_{\mathrm{half}}$ 
& $\sigma_{\mathrm{v}}$ \\

\hline
Halo1445\_E2 & Main Halo & $1.23 \times 10^{9}$ & $4.87 \times 10^{4}$ & $-2.24$ & 22.65 & $0.46 \times 10^{9}$ & $\sim 3.46 \times 10^{8}$ & 0.12 & 5.80\\
Halo1459\_E2 & Main Halo & $1.42 \times 10^{9}$ & $3.53 \times 10^{5}$ & $-2.04$ & 23.73 & $0.48 \times 10^{9}$ & $\sim 5 \times 10^{8}$ & 0.21 & 6.13 \\
Halo624\_E2  & Main Halo & $2.45 \times 10^{9}$ & $4.41 \times 10^{5}$ & $-2.02$ & 27.52 & $0.82 \times 10^{9}$ & $\sim 1.92 \times 10^{8}$ & 0.19 & 8.19\\
Halo600\_E2  & Main Halo & $3.44 \times 10^{9}$ & $6.01 \times 10^{5}$ & $-1.49$ & 32.03 & $1.28 \times 10^{9}$ & $\sim 0.96 \times 10^{8}$ & 0.24 & 6.96 \\
Halo605\_E2  & Main Halo & $3.32 \times 10^{9}$ & $2.85 \times 10^{6}$ & $-1.35$ & 31.58 & $0.76 \times 10^{9}$ & $\sim 3.58 \times 10^{8}$ & 0.28 & 8.86 \\
Halo339\_E2  & Main Halo & $5.23 \times 10^{9}$ & $5.73 \times 10^{6}$ & $-1.05$ & 36.92 & $1.45 \times 10^{9}$ & $\sim 2.8 \times 10^{8}$ & 0.46 & 8.98\\
Halo261\_E2  & Main Halo & $6.57 \times 10^{9}$ & $1.55 \times 10^{7}$ & $-1.06$ & 39.95 & $2.08 \times 10^{9}$ & $\sim 0.56 \times 10^{8}$ & 0.43 & 10.74\\
Halo383\_Massive\_E2 & Main Halo & $7.46 \times 10^{9}$ & $7.42 \times 10^{7}$ & $-0.82$ & 29.59 & $3.12 \times 10^{9}$ & $\sim 6.04 \times 10^{8}$ & 0.91 & 15.61\\
\hline

Subhalo418 & Subhalo & $9.20 \times 10^{7}$ & $3.60 \times 10^{3}$ & $-2.2107$ & 5.98 & $1.88 \times 10^{6}$ & $ 6.4 \times 10^{8}$ & 0.09 & 3.95\\
Subhalo220 & Subhalo & $1.71 \times 10^{8}$ & $5.31 \times 10^{4}$ & $-2.2955$ & 4.85 & $3.13 \times 10^{6}$ & $ 2.37 \times 10^{8}  $ & 0.21 & 2.41 \\
Subhalo8   & Subhalo & $2.12 \times 10^{8}$ & $1.80 \times 10^{3}$ & $-2.7447$ & 6.94 & $1.99 \times 10^{7}$ & $  4.54 \times 10^{8}$ & 0.07 & 4.23\\
Subhalo2   & Subhalo & $3.16 \times 10^{8}$ & $2.72 \times 10^{4}$ & $-2.0798$ & 13.86 & $6.90 \times 10^{7}$ &  $ 9.49 \times 10^{8}$ & 0.13 & 4.98 \\
\hline
\end{tabular}
\end{table*}

\begin{figure*}
    \centering
    \includegraphics[width=0.9\textwidth]{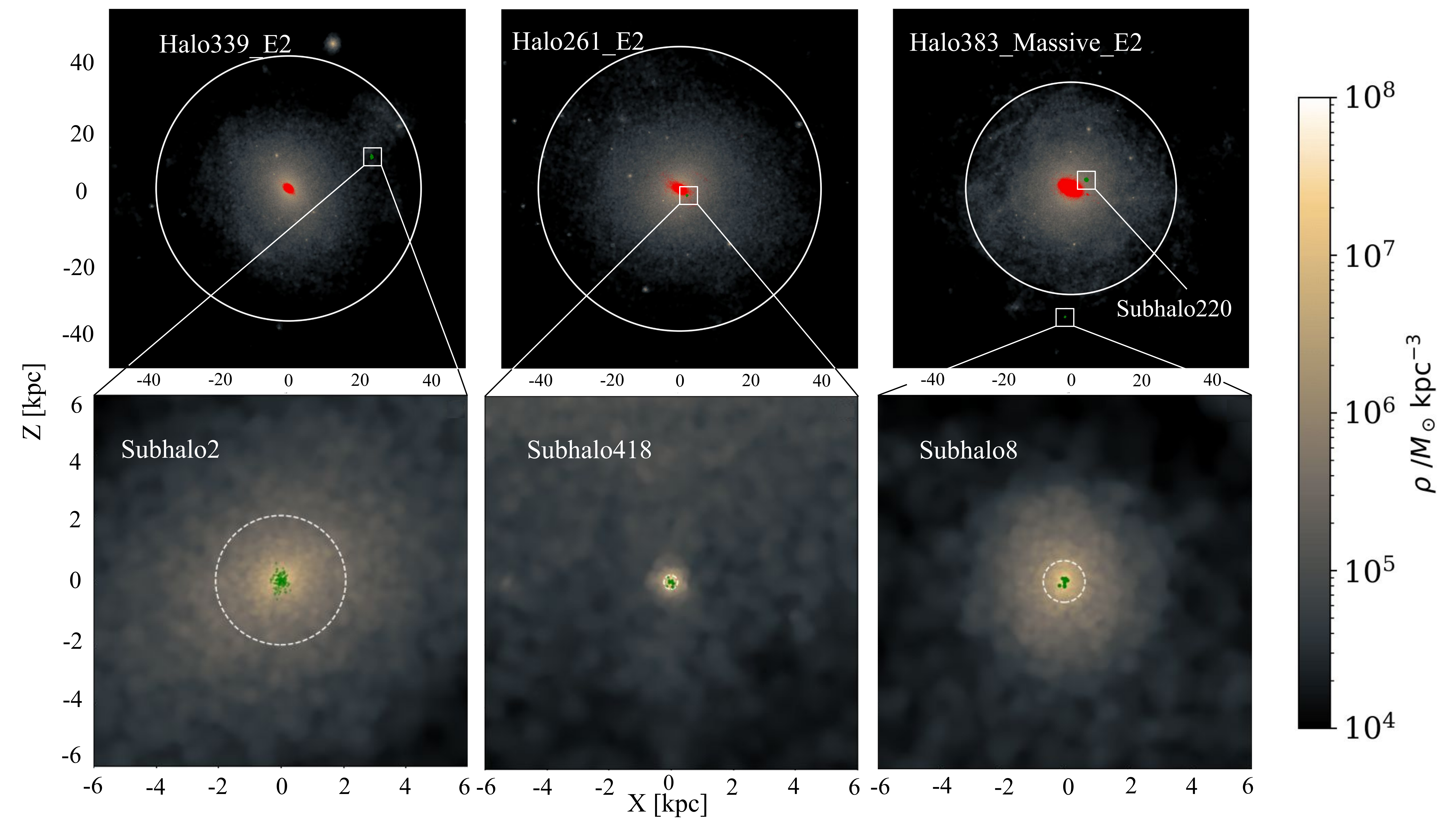}
    \caption{A visual overview of a selection of the simulated EDGE2 dwarfs used in this study, and their subhaloes. The background shows the projected dark matter density $\rho$ in $ \rm M_\odot \rm kpc^{-3}$. The top panels show the three main haloes that have companion subhaloes that meet the criteria set out in \S\ref{subsubsection: Dwarfs-of-Dwarfs}. The red dots mark the stars in the main haloes, while the green dots mark the stars in the subhaloes. The white circles indicate the virial radii ($r_{200}$) of each main halo at $z = 0$. The bottom panels show zoomed-in views of the subhaloes, with the dashed white circle highlighting their respective $r_{\mathrm{max}}$ values at $z = 0$. From the $x$--$z$ projection, we see that Subhalo8 is located beyond the virial radius of its host, Halo383\_Massive\_E2. All other subhaloes lie within the virial radii of their respective host dwarf galaxies. The distances of the subhaloes from the centres of their host haloes are 17.7~kpc (Subhalo418), 29.3 kpc (Subhalo2), 14.4~kpc (Subhalo220), and 38.9 kpc (Subhalo8; and see also Table \ref{tab:halo_properties}).}
    \label{fig:all_subhalos.pdf}
\end{figure*}

\label{subsubsection: Dwarfs-of-Dwarfs}
We also identify satellite dwarf galaxies of dwarf hosts (`dwarfs-of-dwarfs') in the EDGE2 simulations at $z=0$ based on the following selection criteria: 
\begin{itemize}
    \item they must contain both stellar and dark matter components within a radius, $r_{\rm max}$, defined to be the radius at which the circular speed $\left(v_{\rm max} = \sqrt{GM(<r_{\rm max})/r_{\rm max}}\right)$ is maximized (where $G$ is Newton's gravitational constant and $M(<r)$ is the total enclosed mass in a  spherical shell, $r$); 
    
    \item their `contamination fraction' (the fraction of lower resolution particles within $r_{200}$) must be less than 0.001, indicating that they are well-resolved subhaloes; and (also true in case of main haloes).
    
    \item they must have at least five stellar particles with metallicities \([ \mathrm{Fe/H} ] > -7 \) (see footnote 8), measured within \( r_{\mathrm{max}} \) at redshift \( z = 0 \)

    \item For the dwarf-of-dwarf systems, the corresponding numbers of stellar particles within $r_{\max}$ at $z=0$ are 152, 20, 10, and 286 for Subhalo2, Subhalo418, Subhalo8, and Subhalo220, respectively. Thus, the stellar properties of the lowest-mass systems should be interpreted with the corresponding particle-sampling limitations in mind.
\end{itemize}

We adopt $r_{\max}$ as the subhalo boundary since it remains well-defined even after a subhalo falls into the virial radius of its larger host galaxy. It allows us to use a more restrictive and well-defined boundary that better reflects the extent of the stellar component. The stellar populations are centrally concentrated and lie well within $r_{\max}$ as can be seen in Fig.~\ref{fig:all_subhalos.pdf}. We identify four subhaloes that satisfy the above criteria, of which three lie within the virial radius of a more massive host. Subhaloes meeting these criteria are labeled according to their halo finder IDs and shown in Fig.~\ref{fig:all_subhalos.pdf}. Halo261\_E2 hosts one such subhalo (Subhalo418), Halo339\_E2 also hosts one (Subhalo2), and Halo383\_Massive\_E2 contains two (Subhalo8 and Subhalo220). All identified subhaloes are currently located within the virial radii of their respective host dwarf galaxies at $z=0$, except for Subhalo8.

\subsubsection{Simulated galaxy properties}

Table \ref{tab:halo_properties} shows a summary of dark matter and stellar properties of the simulated EDGE2 main haloes and subhaloes used in this study. \citet{10.1093/mnras/staf1058} showed that the EDGE2 dwarfs have stellar masses, stellar and gas-phase metallicities, sizes and gas masses comparable to observed dwarfs in the nearby Universe. In Appendix \ref{section:mdfs}, we show additionally that the metallicity distribution functions (MDFs) of both the simulated dwarfs and the dwarfs-of-dwarfs that we study in this paper give a good qualitative agreement with those of observed dwarf galaxies of similar stellar mass.

\section{Results}\label{sec:results}

\subsection{Tides as the origin of the SMZR plateau}
\label{section:results/tides}

\begin{figure}
    \centering
    \includegraphics[width=1\linewidth]{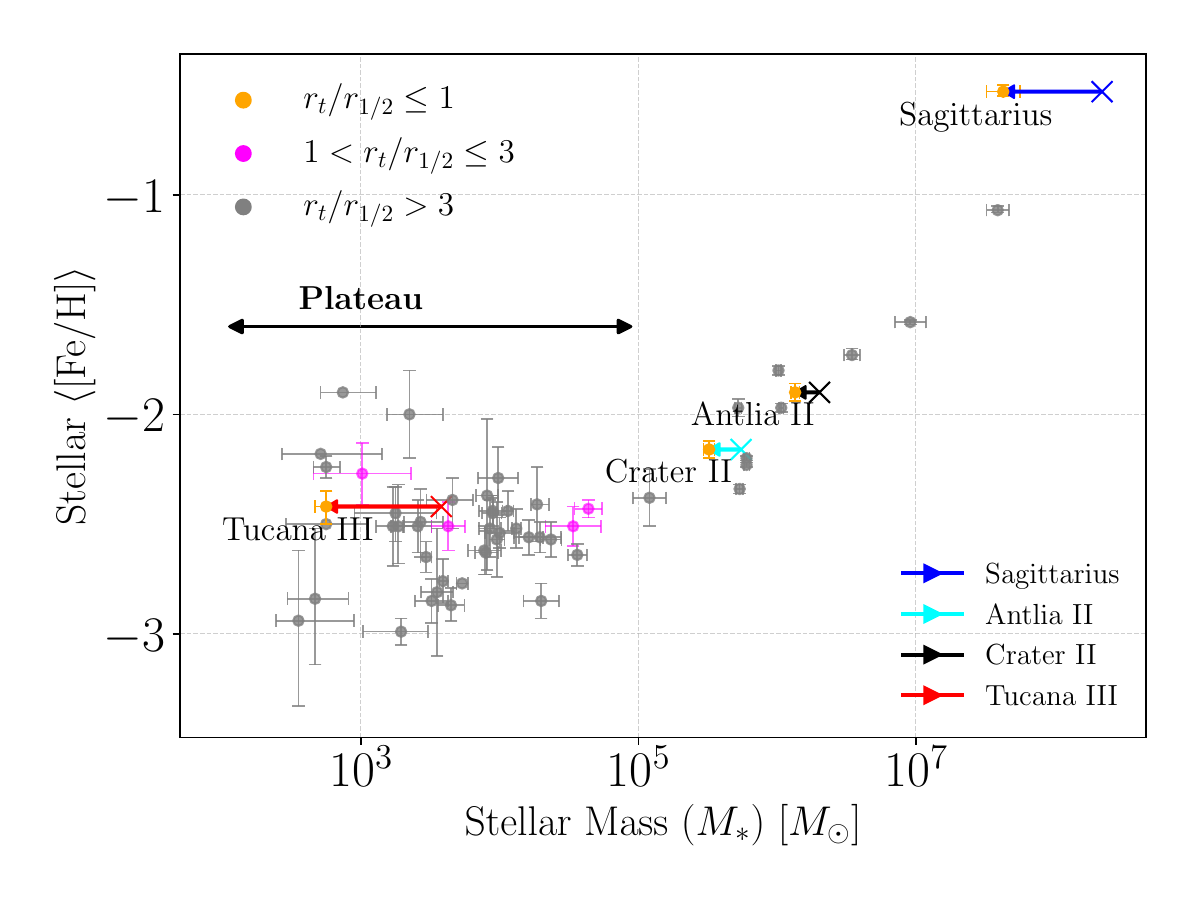}
    \caption{The SMZR for MW dwarf galaxies (data points), with the plateau region indicated. Points are colour-coded by the ratio of dynamical tidal radius to half-light radius ($r_t/r_{1/2}$) in the combined potential of the MW and LMC (Senkevich et al., in prep.), serving as a proxy for the importance of tides for each galaxy (orange: strong; magenta: intermediate; grey: weak). The crosses and arrows show an empirical estimate of tidal evolution in the SMZR plane for all galaxies in the strong tides regime: Sagittarius, Tucana III, Crater II, and Antlia II (see text for details). Notice that all galaxies in the strong tides regime shift leftwards in the SMZR, but only Sagittarius and Tucana III become clear outliers. Dwarf galaxies that orbit in weaker tidal fields show no significant displacement. This suggests that, while tidal stripping contributes to scatter in the SMZR plateau, it cannot be the dominant cause of the plateau.}
    \label{fig:tidess.png}
\end{figure}
We begin by examining whether the plateau in the SMZR could be explained purely by the effects of tidal stripping. Fig.~\ref{fig:tidess.png} presents the recent data on stellar mass and mean spectroscopic metallicity for MW dwarf galaxies \citep{pace2024local}. The plot is colour-coded by the ratio of the tidal radius to the galaxy's half-light radius, $r_t/r_{1/2}$, as calculated in Senkevich et al. (in preparation). The orbits of dwarfs were rewound in the combined gravitational potential of the MW and the Large Magellanic Cloud (LMC). The tidal radii were evaluated at the point of maximum tides (i.e. the closest approach to the MW; \citealt{king1962structure,read06tides}). We also examined the potential contribution of the LMC to the tidal field and found that its influence is generally subdominant compared to that of the MW. A possible exception is Tucana IV, which may have experienced stronger LMC-induced tides \citep{simon2020birds}; however, current evidence for significant mass loss in this system remains inconclusive.

We use $r_t/r_{1/2}$ as a heuristic indicator of tidal influence. Systems with $r_{\mathrm{t}}/r_{1/2} \lesssim 1$ are considered to be undergoing strong tidal effects (i.e. sufficiently strong that their bound stellar mass will be impacted), while larger values indicate a progressively weaker tidal influence. This metric is inspired by \citet{pace2022proper}, where it was shown that the systems where this ratio is less than 1 are all tidally stripping. Thus, galaxies with $r_t/r_{1/2} \leq 1$ are strong candidates for having experienced tidal stripping of their stars such that they might move significantly in the SMZR plane. These are: Sagittarius, Antlia II, Crater II, and Tucana III (orange data points in Fig.~\ref{fig:tidess.png}).

Sagittarius is a well-established case of a dwarf galaxy undergoing strong tidal disruption, having lost a substantial fraction of its stellar mass \citep{ibata2001galactic,majewski2003two,niederste2010re}. By structurally reassembling the galaxy, \citet{niederste2010re} estimated the luminosity for the progenitor in the range ($9.6 - 13.2 \times 10^{7} \,) \rm L_\odot$. Taking the average of their upper and lower luminosity bounds, and combining this with a mass-to-light ratio of $M_*/L_V = 2 \, \rm M_\odot/L_\odot$ from \citet{pace2024local}, yields our adopted pre-infall stellar mass of $ 2.2 \times 10^8$\,M$_\odot$.  According to \citet{cunninghamSag24}, Sagittarius has a weak radial metallicity gradient of $-0.1$ to $-0.2$\,dex$/$kpc and hence we assume a pre-infall metallicity for Sagittarius comparable to its metallicity today. With these data and assumptions, and using the $z=0$ stellar mass from \citet{pace2024local}, we can determine empirically how Sagittarius moved through the SMZR due to tides. This is marked on Fig.~\ref{fig:tidess.png} by the blue cross which is connected to Sagittarius's present day properties (orange data point) by a blue arrow.

Tucana III, like Sagittarius, has lost a substantial fraction of its stellar mass to its prominent tidal tails while retaining a relatively constant stellar metallicity \citep{drlica2015eight, shipp2018stellar,Li2018The}. We adopt the progenitor stellar mass estimate reported by \citet{shipp2018stellar} (their Table 2). This infers the pre-infall stellar mass from the angular width of the stellar stream and the enclosed mass of the Milky Way at the stream's orbital radius, yielding a pre-infall $M_* = 3.8 \times 10^{3}\, \rm M_\odot$. We mark Tucana III's time evolution in the SMZR plane by the red cross and red arrow on Fig.~\ref{fig:tidess.png}.

The remaining two candidates for strong tidal stripping are Crater II and Antlia II. Recent deep photometry from the DELVE survey has found structure around Crater II consistent with tidal debris \citep{coppi2024silla,limberg2026s,atzberger2026decam}. This is supported by the discovery of RR Lyrae stars associated with Crater II up to 13 half light radii from its centre \citep{vivas26}. Similar evidence for tidal features around Antlia II remain to be found, however we can gain further insight into tides around both Crater II and Antlia II using stellar kinematics. \citet{ji2021kinematics} used the kinematics of stars in Crater II and Antlia II from the Southern Stellar Stream Spectroscopic Survey (S$^5$), combined with numerical models, to explore the impact of tides on these systems. For Crater II, they found that it could have lost $\sim 70 \%$ of its initial stellar mass due to tidal interactions. For Antlia II, they found that the system is unlikely to have lost more than half of its stellar mass. Taking the upper limits for stellar mass loss from \citet{ji2021kinematics}, and assuming negligible metallicity evolution, similarly to Sagittarius and Tucana III, we mark the pre-tidal location of Crater II (cyan cross and arrow) and Antlia II (black cross and arrow) on the SMZR in Fig. \ref{fig:tidess.png}.

From Fig. \ref{fig:tidess.png}, we can see that only Sagittarius and Tucana III have noticeably shifted their location in the SMZR due to tides. Antlia II and Crater II show us that systems can be tidally affected while having little impact on their location in the SMZR, a point recently emphasised by \citet{riley2025auriga}. This is because dwarf galaxies have to lose significant stellar mass and be on the verge of total disruption, like Sagittarius and Tucana III, to shift significantly in the SMZR. Galaxies with weak ($1 < r_t/r_{1/2} \leq 3$; magenta points) or very weak ($r_t/r_{1/2} > 3$; grey points) tides lie on the canonical SMZR. This demonstrates that, while tidal stripping can certainly drive individual outliers in the SMZR, it is unlikely to be the dominant origin of the SMZR plateau as a whole. We explore this further using tidally impacted EDGE2 `dwarfs-of-dwarfs' in \S\ref{section:dwarfs-of-dwarfs}.

\subsection{Stochastic SMZR trajectories and quenching in the plateau}
\label{section:results/quench}
In this section, we investigate whether early quenching plays a role in the origin of the plateau in the SMZR. To assess this, we study how isolated dwarf galaxies, drawn from the EDGE2 simulation suite (see \S\ref{sec:method}), move through the SMZR as a function of time. We show that galaxies go through a period of highly stochastic motion through the SMZR at early times ($M_* < 10^5$\,M$_\odot$) before evolving along the canonical SMZR at later times. As such, if dwarf galaxies are quenched at such early times (e.g. by reionisation or by infall to the Milky Way), then their locations will be `frozen-in' on the SMZR inducing scatter that could explain the plateau. We explore the physical origins of this early stochastic motion through the SMZR in \S\ref{sec:smzrscat}.

\begin{figure}
    \centering
    \includegraphics[width=1\linewidth]{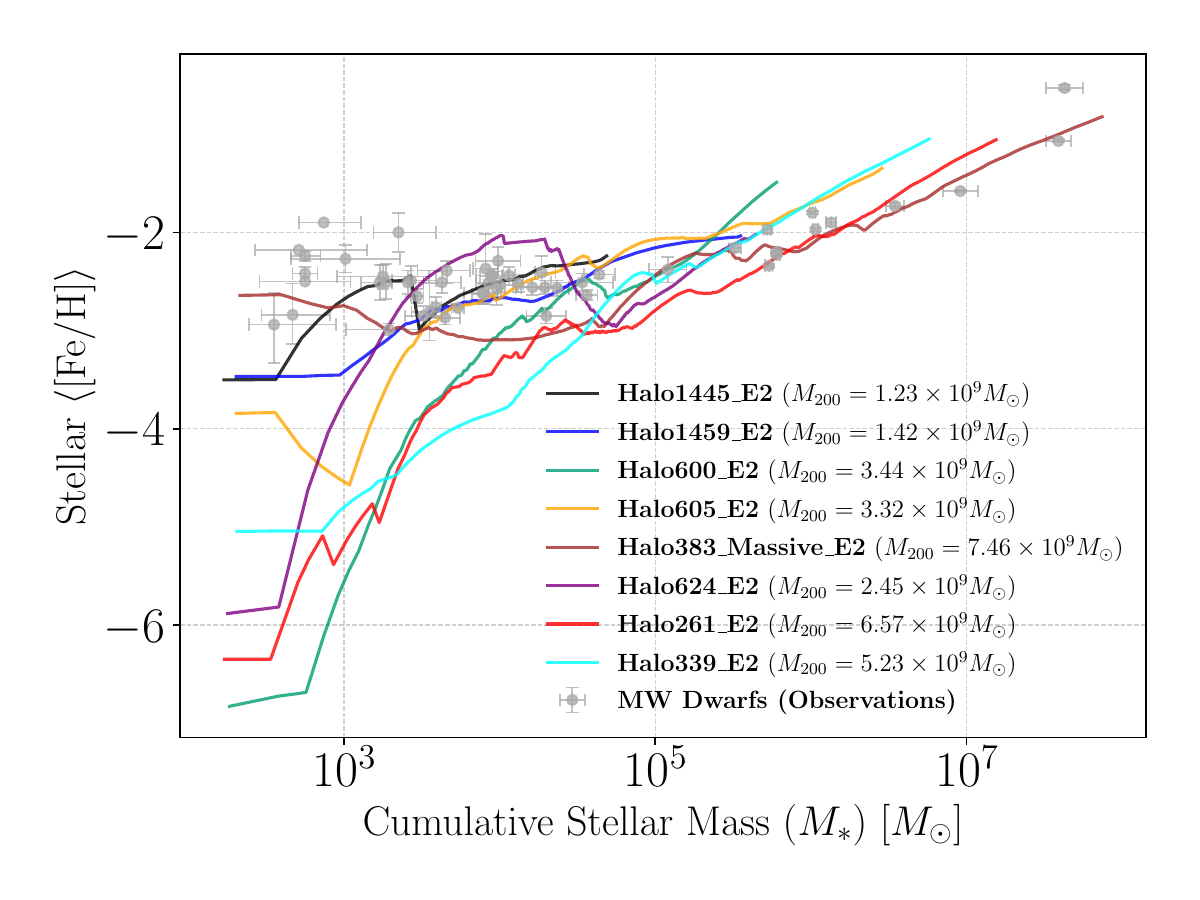}\\
    \vspace{-4mm}
    \includegraphics[width=1\linewidth]{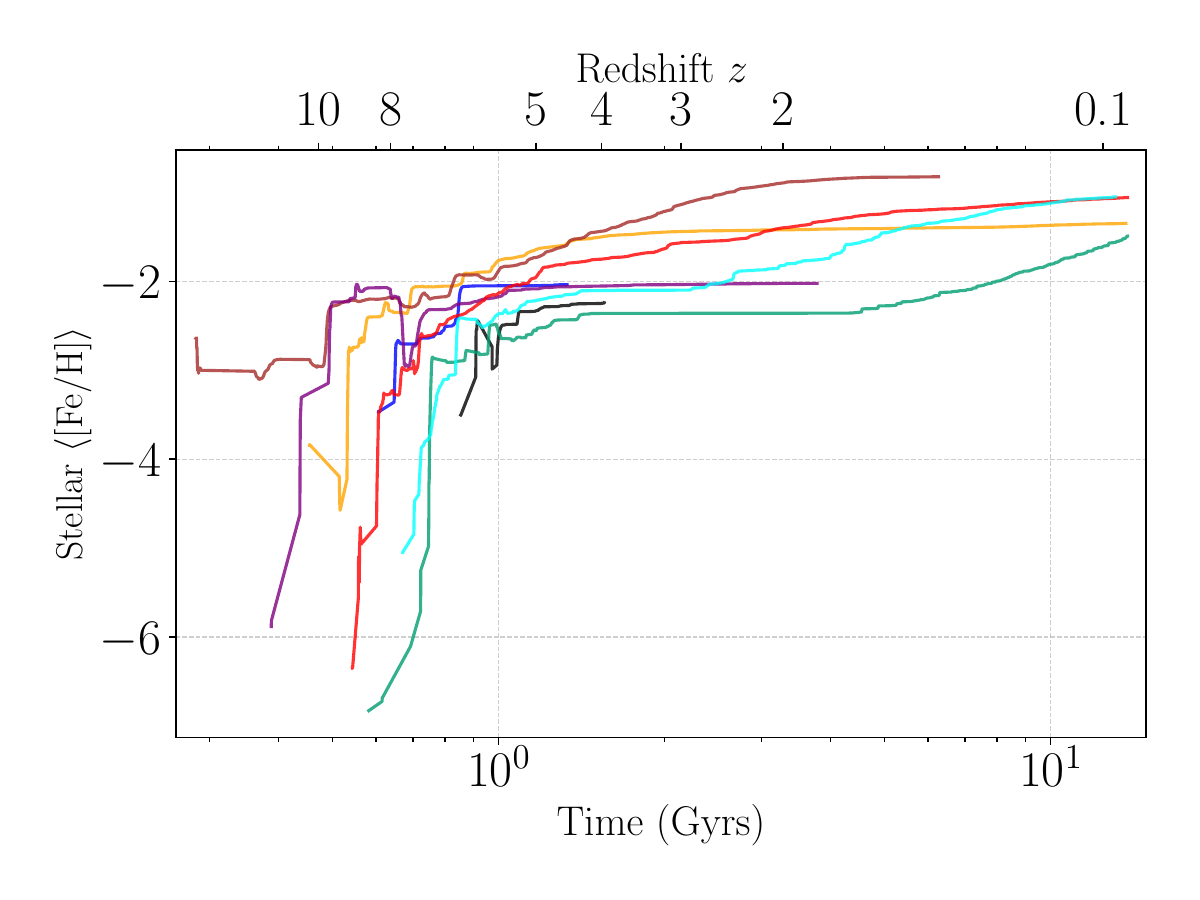}
    \vspace{-8mm}
    \caption{{\bf Top:} The evolution of EDGE2 isolated dwarfs in the SMZR plane. Overplotted are the data for MW dwarfs (grey data points). Notice that above $M_* > 10^5$\,M$_\odot$, galaxies evolve along a SMZR comparable to the real data. Below this mass scale, however, there is significant scatter in the trajectories. If these dwarfs were to quench (e.g. due to infall to a larger host) while their stellar masses are below $M_* \sim 10^5$\,M$_\odot$, then this scatter would be frozen in, potentially contributing to the observed plateau. {\bf Bottom:} The time (bottom axis) and redshift (top axis) evolution of the mean stellar metallicity of isolated EDGE2 dwarfs. The lines show individual haloes, coloured as in the top panel. Notice that the dwarfs rapidly enrich to ${\rm \langle[Fe/H]\rangle} \sim -3$ in less than $\sim 100$\,Myrs. Quenching is very unlikely to occur fast enough to freeze-in dwarfs below  ${\rm\langle[Fe/H]\rangle} \sim -3$, explaining why we do not find MW dwarfs at such low metallicity (see the grey points in the top panel). Finally, notice that Halo383\_Massive (brown) starts out at ${\rm \langle[Fe/H]\rangle} \sim -3$. This is an artifact of the metallicity cut of $\rm [Fe/H] > -7$ used to make this figure. Lower metallicity stars than this rapidly enrich Halo383\_Massive (see Appendix \S\ref{section:appendix_383}).}
    \vspace{-5mm}
    \label{fig:smzr_feh_time}
\end{figure}

We determine how EDGE2 dwarfs move through the SMZR by calculating each dwarf's cumulative stellar mass as a function of time, $M_*(t)$, and its stellar mass-weighted mean stellar metallicity as a function of time, \( {\rm \langle[Fe/H]\rangle}(t) \), computed following Equation (4) in \cite{escala2018modelling}, as:

\begin{equation}  
     {\rm \langle[Fe/H]\rangle} = \frac{\sum_{i=1}^{N} \mathrm{[Fe/H]}_i \, m_i}{\sum_{i=1}^{N} m_i}
     \label{eq:escala_equation}
\end{equation}

where \( \mathrm{[Fe/H]}_i \) and \( m_i \) denote the metallicity and mass of the \( i^{\text{th}} \) stellar particle respectively, and \( N \) is the total number of star particles within the halo. We use only stars selected at $z=0$, tracing their trajectory through the SMZR using stellar ages. We make this choice as it matches what observers calculate using observations of resolved stellar populations in nearby galaxies \citep[e.g.][]{2009AJ....138..558A}. 

By using the $z=0$ stellar population, our calculation naturally includes stars that may have been accreted via mergers throughout the lifetime of galaxy. While many simulations typically only track `in-situ' star formation (stars born within the main progenitor; e.g. \citealt{fitts2017fire,chiti2021extended}), our approach ensures a more faithful comparison with observational data \citep[e.g.][]{go2025understanding}, where distinguishing between in-situ and accreted populations is often not feasible \citep[e.g.][]{brauer2022possibilities}. As discussed in \S\ref{section:main haloes}, we use all stellar particles with \([ \mathrm{Fe/H} ] > -7 \) within the virial radius, \( r_{200} \), of each halo at \( z = 0 \). In Appendix \ref{section: cut -4}, we show that our results are not sensitive to this choice.

Fig.~\ref{fig:smzr_feh_time} (top panel) shows the evolutionary tracks of the isolated EDGE2 dwarf galaxies, calculated as described above, in the SMZR plane. The MW satellites from Fig.~\ref{fig:tidess.png} are overplotted in grey for comparison. 

Firstly, notice that at higher stellar masses (\( M_{*} > 10^{5} \, \mathrm{M}_\odot \)), the EDGE2 dwarfs evolve along a similar SMZR to the observed data (grey data points). This can explain why, at higher stellar mass, there is a tight correlation between $M_*$ and ${\rm \langle[Fe/H]\rangle}$. We will explore this further in a separate companion paper. Our focus in this paper, however, is on the plateau region at lower stellar masses, (\( M_{*} \lesssim 10^{5} \, \mathrm{M}_\odot \)).

Notice that at these lower stellar masses, the EDGE2 dwarfs show a significant scatter. They start out with order-of-magnitude differences in their mean metallicity at $M_* < 10^3$\,M$_\odot$ and they also exhibit significant variation in their trajectories up to $M_* \sim 10^5$\,M$_\odot$.

Before examining the origin of this scatter in \S\ref{sec:smzrscat}, it is useful to address the apparent discrepancy between the simulated and observed SMZR at $M_* \lesssim 10^{5}\,\mathrm{M}_\odot$. If the isolated EDGE2 dwarfs were to quench and remain frozen in this low-mass regime, the simulations would predict the existence of systems with ${\rm \langle[Fe/H]\rangle} \sim -7$ at $M_* \sim 10^{2}\,\mathrm{M}_\odot$ and ${\rm \langle[Fe/H]\rangle} \sim -4$ at $M_* \sim 10^{4}\,\mathrm{M}_\odot$, none of which have been observed. This can be understood, however, by considering the time evolution of the mean metallicity, which we show in Fig. ~\ref{fig:smzr_feh_time} (bottom panel). The EDGE2 dwarfs evolve almost vertically in this plane below ${\rm \langle[Fe/H]\rangle} \gtrsim -3$, implying that they would need to quench (e.g. via ram pressure stripping on infall to a larger host galaxy) within $\lesssim 100$\,Myr to retain such low metallicities. We defer a detailed calculation of the likelihood of this to future work. Here, we highlight that the rapid self-enrichment to ${\langle \rm[Fe/H]\rangle} \sim -3$ we see in our EDGE2 dwarfs can naturally explain the observed lower bound in the SMZR below $M_* < 10^5$\,M$_\odot$.

Finally, note that the evolutionary track for Halo383\_Massive\_E2 commences at ${\rm \langle[Fe/H]\rangle} \sim -3$. This feature is an artifact of our adopted low-metallicity cut. Halo383\_Massive\_E2 is the most massive system in our sample. Its initial burst of star formation (that comprises stars with ${\rm [Fe/H]} < -7$) raises its metallicity sufficiently fast that the first stars to form above ${\rm [Fe/H]} = -7$ already have a mean metallicity of ${\rm \langle[Fe/H]\rangle} \sim -3$. We show this explicitly in Appendix \ref{section:appendix_383}.

\subsection{Origin of scatter in the SMZR trajectories}\label{sec:smzrscat}

We now turn to the origins of the scatter in SMZR trajectories seen for our EDGE2 dwarfs in Fig.~\ref{fig:smzr_feh_time}. We first study the large scatter in mean metallicity seen in the very first burst of star formation to understand what sets the initial metallicity.

\subsubsection{Density}

\begin{figure} 
    \centering
    \includegraphics[width=0.5\textwidth]{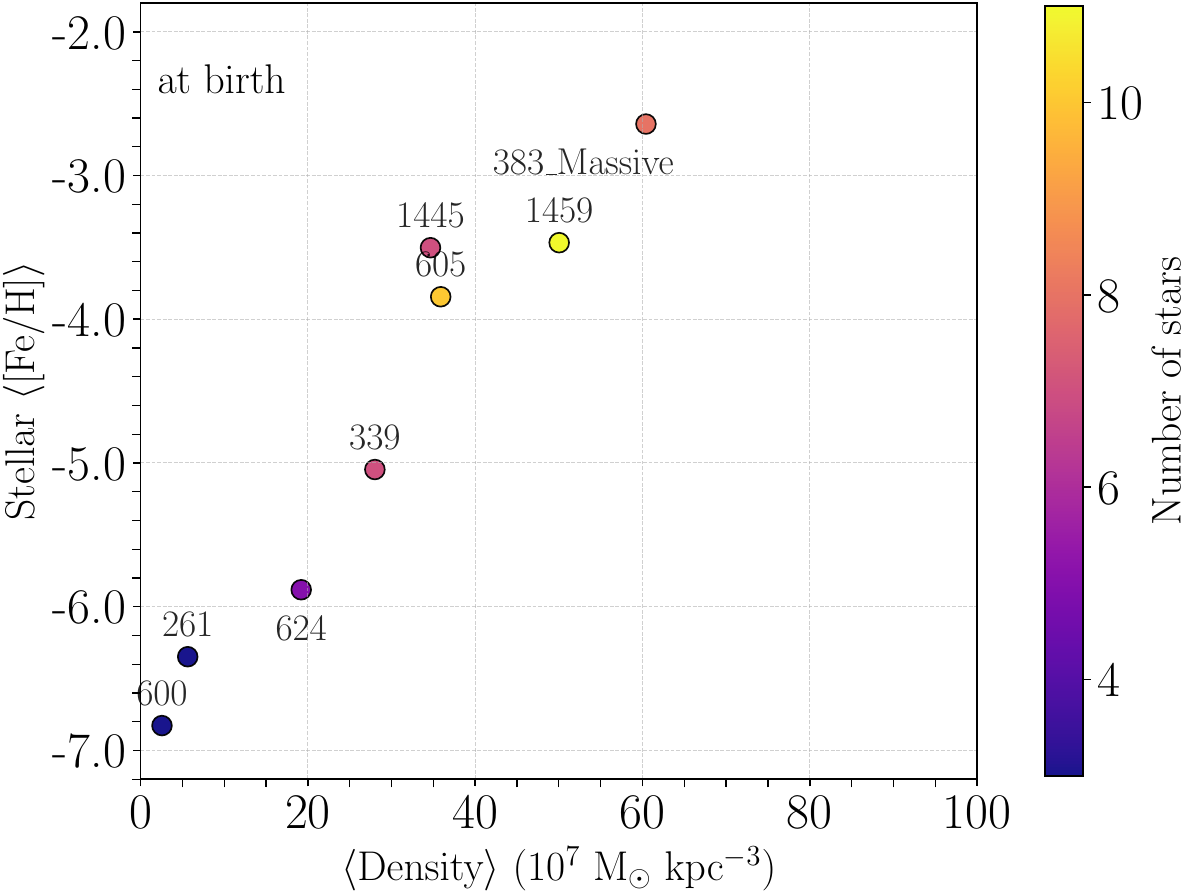} 
    \includegraphics[width=0.5\textwidth]{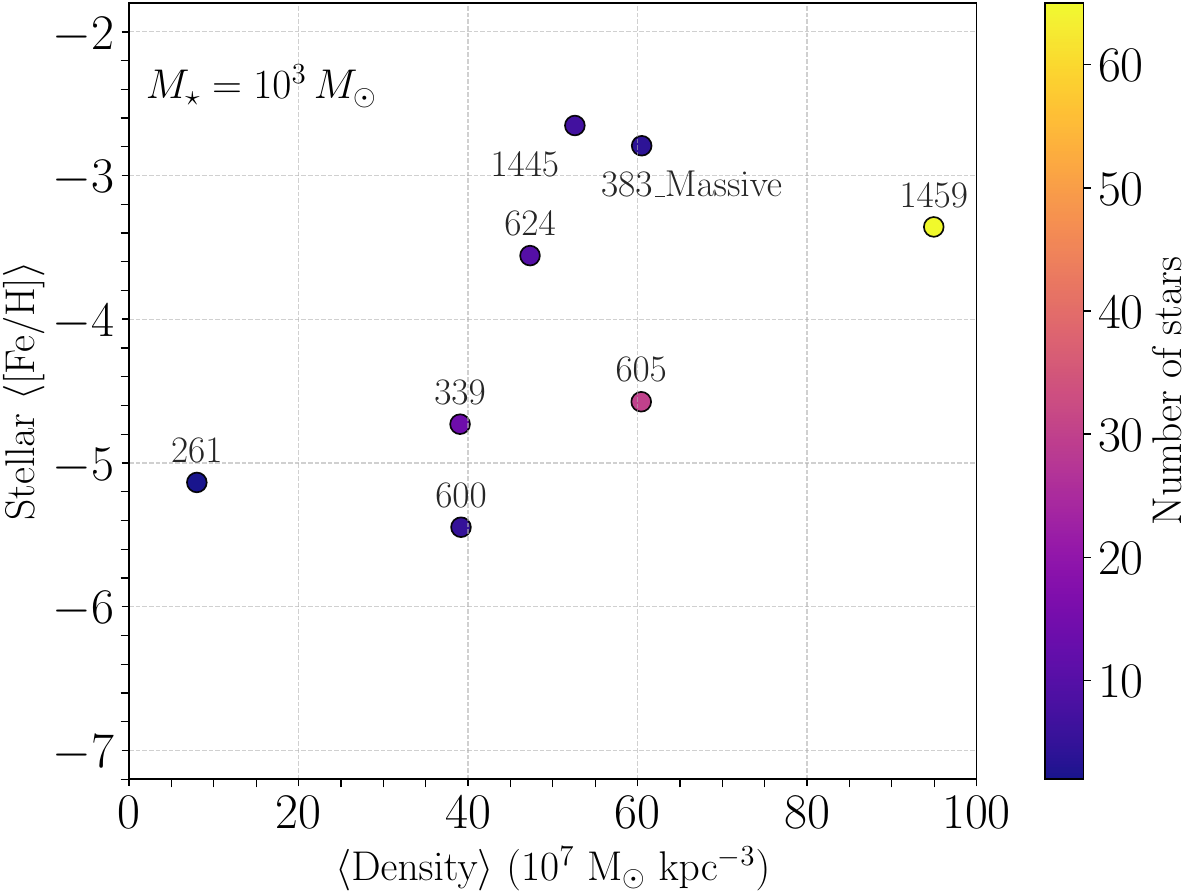}
    \includegraphics[width=0.5\textwidth]{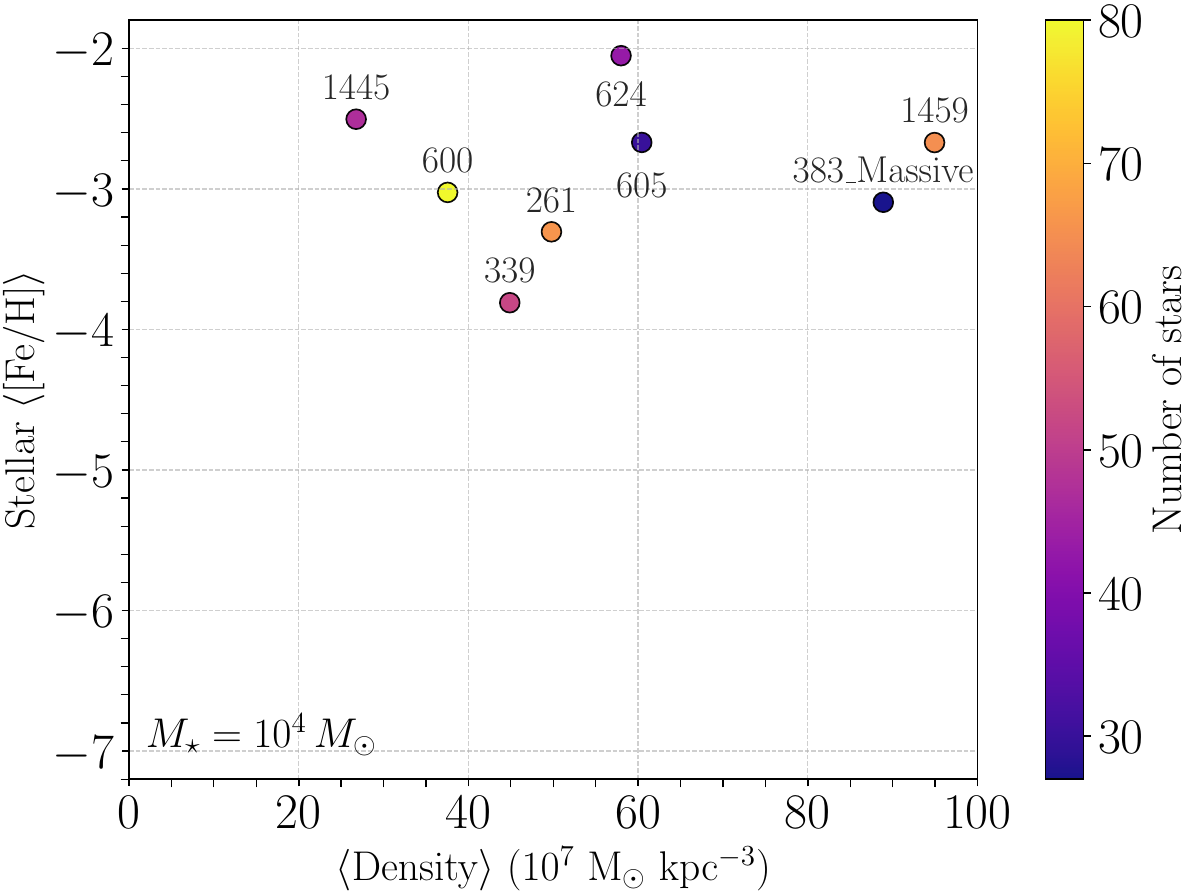}
    \caption{The mean stellar metallicity, ${\rm \langle[Fe/H]\rangle}$, for all stars with [Fe/H] $>-7$, as a function of the central dark matter density of EDGE2 dwarf galaxies, averaged over 30--150\,pc. The top, middle, and bottom panels correspond to densities measured at the onset of the star formation (top panel), and as the dwarf passes through a stellar mass of $10^{3}$ M$_{\odot}$ (middle panel) and $10^{4}$ M$_{\odot}$ (bottom panel). The colourbars show the total number of stars in each dwarf at the moment that ${\langle \rm[Fe/H]\rangle}$ is calculated, including those below our metal cut. This shows that, for all data points, the chemical enrichment is well-resolved. A strong correlation is present at the earliest times but weakens rapidly as star formation proceeds and is gone by $10^{4}$ M$_{\odot}$. This suggests that the central halo density drives the early scatter in the SMZR, while later evolution is governed by additional processes.}
    \label{fig:c_feh_density_grid}
\end{figure}

In Fig.~\ref{fig:c_feh_density_grid}, we show the relation between dark matter density and stellar metallicity for isolated EDGE2 dwarfs. In all panels, the dark matter density is computed by measuring the mean density within a radial range of 30--150 pc\footnote{This range was chosen to encompass resolved radii while remaining close to the size scale at which stars form in EDGE2 dwarfs at high redshift. The inner radius avoids numerical noise at smaller scales, while the outer radius is motivated by observationally relevant scales adopted in previous work \citep{read2019dark}. Our results are not sensitive to this choice.}. When multiple spatially distinct star-forming regions are present, we center this measurement on the region containing the oldest star, selected at $z=0$. The colourbar in all panels shows the total number of stars (including those below our metal cut) in each dwarf at the time at which each data point is plotted.

\begin{figure*}
    \centering
    \includegraphics[width=0.9\textwidth]{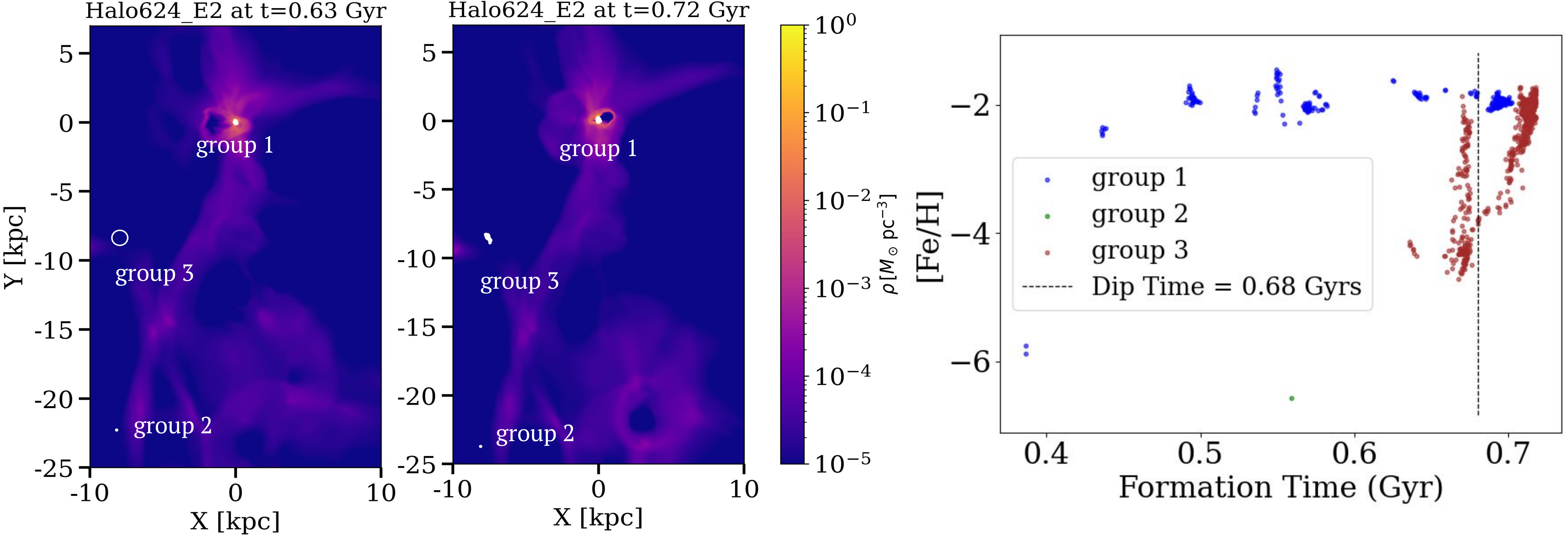}
    \caption{The origin of `dips' in the SMZR trajectories in Fig.~\ref{fig:smzr_feh_time}. This Fig. explores the clearest example of a dip (Halo624\_E2 at time $t \simeq 0.68$\,Gyr) in detail. The left and middle panels show gas density (see the colourbar) and stars (white dots) just before (left) and after (middle) the formation of the dip. Prior to the formation of the dip, there are two distinct stellar groups, marked `group 1' and `group 2'. After dip formation, there is a new group of stars (`group 3') that has much lower metallicity (${\langle \rm[Fe/H]\rangle}\approx-2.66$). The right panel shows [Fe/H] as a function of formation time for individual stars in Halo624\_E2 over this time period. As can be seen, the stars from group 3 (red) are responsible for the dip in ${\langle \rm[Fe/H]\rangle}$ at time $t \simeq 0.68$\,Gyr. After a time $\sim 2.4$ Gyr, groups 1, 2 and 3 merge to contribute to the final stellar mass distribution in Halo624\_E2 at $z=0$.}
    \label{fig:dilution.png}
\end{figure*}

\begin{figure}
    \centering
    \includegraphics[width=1\linewidth]{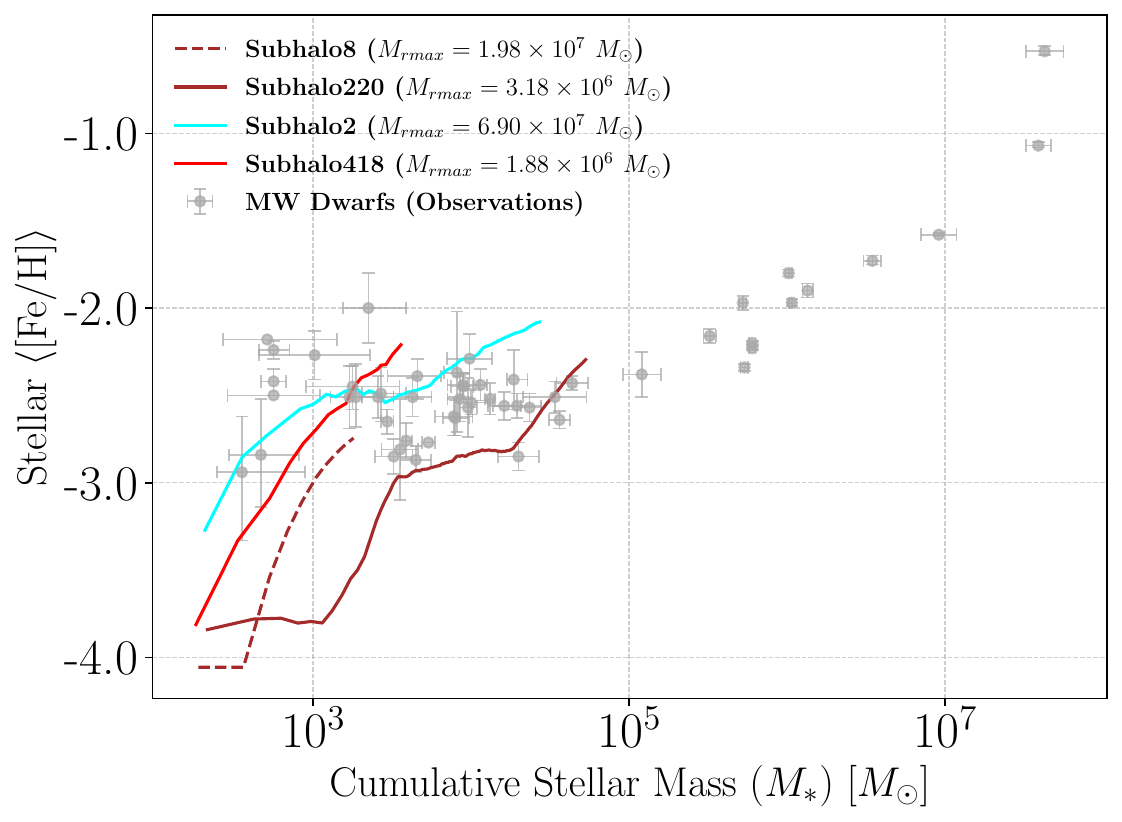}\\
    \includegraphics[width=1\linewidth]{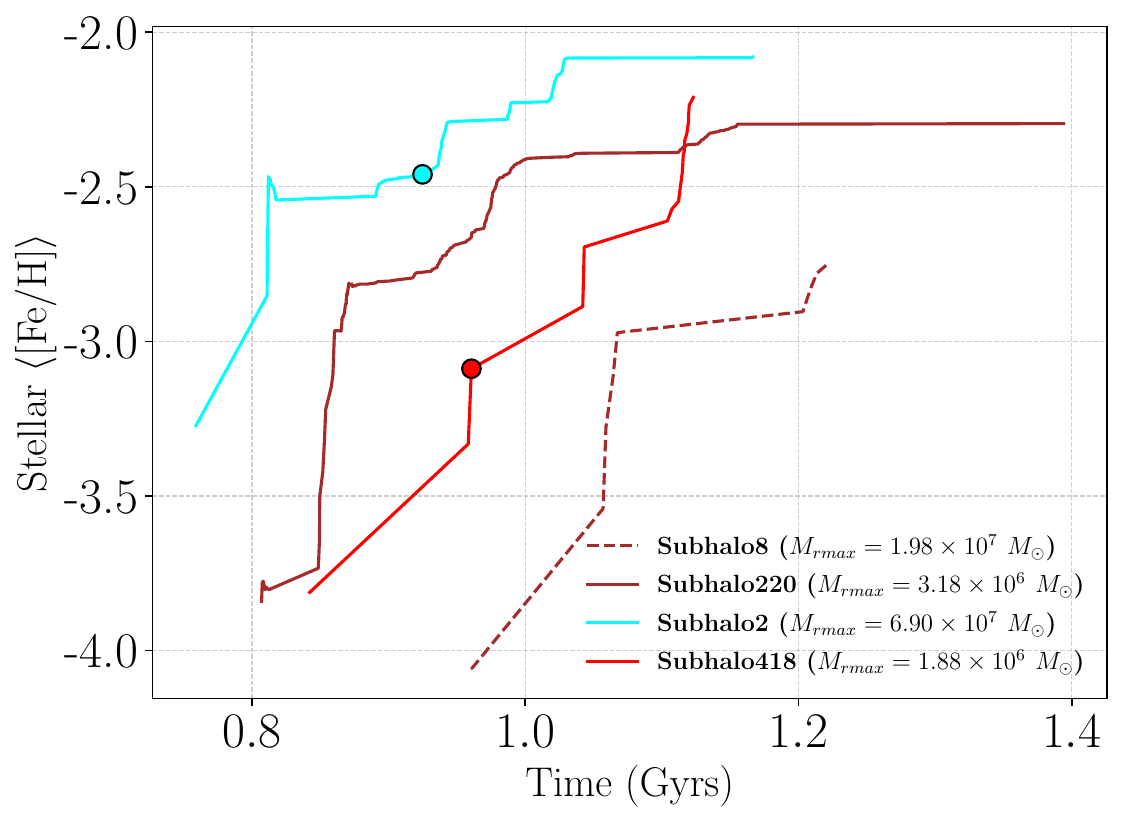}
    \caption{{\bf Top:} The SMZR trajectories of EDGE2 subhaloes that meet the criteria defined in \S\ref{sec:method}. Observational data for the MW dwarfs is overlaid (grey data points). The colour of each track corresponds to the parent main halo of the respective subhalo, as defined in Fig.~\ref{fig:smzr_feh_time}. The methodology is the same as for Fig.~\ref{fig:smzr_feh_time}, but applied to subhaloes. Notice that there is a similar scatter in the SMZR trajectories as for the main EDGE2 haloes. However, because these subhaloes are less massive than the main EDGE2 haloes, this scatter is frozen-in in the SMZR plateau region by reionisation quenching (see Fig. \ref{fig:quench.png}). We predict from this that the plateau will be seen in all environments. {\bf Bottom:} The time evolution of SMZR trajectories of EDGE2 subhaloes. The markers denote the position at which the dark matter density, gas density, gas pressure and gas iron mass fraction are shown in Fig. \ref{fig:six_images}.}
    \label{fig:mzr_subhalos}
\end{figure}

As can be seen from Fig.~\ref{fig:c_feh_density_grid}, the initial metallicity in Fig. \ref{fig:smzr_feh_time} (top panel) correlates strongly with the central density of the halo (Pearson coefficient: $r=0.96$, $p=1.23\times10^{-4}$). As shown in Appendix \ref{section:lineargn}, this is ultimately driven by a correlation between the mean star formation rate during the first burst and the dark matter density (c.f. the DarkLight model in \citealt{kim2026edge}). A higher star formation rate leads to more rapid enrichment and, therefore, a higher mean stellar metallicity. This correlation with density is not affected by our choice of metallicity floor and remains even if we choose a floor of [Fe/H]$>-4$ instead (see Appendix \ref{section: cut -4}).

However, the correlation between central density and mean stellar metallicity does not persist as the haloes evolve. The middle and bottom panels of Fig.~\ref{fig:c_feh_density_grid} show the same relation, but with the metallicity averaged over the time required to reach stellar masses of $10^3$ and $10^4$ M$_\odot$, respectively. While a weak correlation remains at $M_* \sim 10^3$ M$_\odot$ ($r=0.59$, $p=1.25\times10^{-1}$), it vanishes by $M_* \sim 10^4$ M$_\odot$ ($r=0.09$, $p=8.23 \times 10^{-1}$). This loss of correlation suggests that additional physical processes introduce scatter as star formation progresses. We discuss these, next.

\subsubsection{Merger-induced dilution}

Several dwarfs in our sample exhibit `dips' in their SMZR trajectories (Fig.~\ref{fig:smzr_feh_time}), where their cumulative stellar mass increases but their ${\rm \langle[Fe/H]\rangle}$ decreases. The clearest example is Halo624\_E2. We explore this case in detail in Fig.~\ref{fig:dilution.png}. The leftmost panel illustrates the stellar distribution in Halo624\_E2 at $t \simeq 0.63$\,Gyr, just prior to the observed dip in the ${\rm \langle[Fe/H]\rangle}$ evolution. The stars (white points) are overlaid on the gas density field (shown in the background). At this time, the primary system (group~1) dominates the stellar mass, with ${\rm \langle[Fe/H]\rangle}\approx-2.0$, while a small, extremely metal-poor companion (group~2) contributes negligibly to the mass. The empty circle indicates the future birth site of group~3. By $t \simeq 0.72$\,Gyr (the middle panel), a new population -- group~3 -- has emerged. All group~3 stars form in the interval $0.63<t<0.72$\,Gyr (median $t_{\rm form}=0.71$\,Gyr) with a significantly lower metallicity, ${\rm \langle[Fe/H]\rangle}\approx-2.66$. Although these groups are spatially distinct at this stage, they subsequently merge together after $\sim 2.4$ Gyr. The impact of this event is captured in the rightmost panel of Fig.~\ref{fig:dilution.png}, which shows the [Fe/H] and formation time of individual stars in Halo624\_E2, formed over this time period. Because a substantial number of these low-metallicity stars are born in a short span of time, the global ${\rm \langle[Fe/H]\rangle}$ of the halo falls sharply at $t\approx0.68$\,Gyr. The metallicity then recovers as subsequent star formation produces more metal-rich stars in the primary system. The emergence of this newly formed, moderately metal-poor, population therefore drives the temporary decrease in the global stellar metallicity of Halo624\_E2, producing the dip observed in its SMZR trajectory in Fig.~\ref{fig:smzr_feh_time}.

While Halo624\_E2 provides the clearest illustration of merger-driven dilution, similar behaviour is observed in other systems in our sample, most notably Halo605\_E2 between $t=0.46-0.53$\,Gyrs, and Halo1445\_E2 between $t=0.91-1.01$\,Gyrs. In these cases, the amplitude of the dip is smaller, but the physical mechanism remains the same: the accretion of a low-metallicity nearby group of stars.

Such dips due to merger-induced dilution can only happen at low stellar mass in the plateau region of the SMZR. This is because at later times, as $M_*$ increases, the probability of a merger having a sufficiently high stellar mass and low metallicity, as compared to the primary galaxy, becomes increasingly small.

\subsection{Dwarfs-of-Dwarfs}
\label{section:dwarfs-of-dwarfs}

\begin{figure*}
    \centering
    \includegraphics[width=\textwidth]{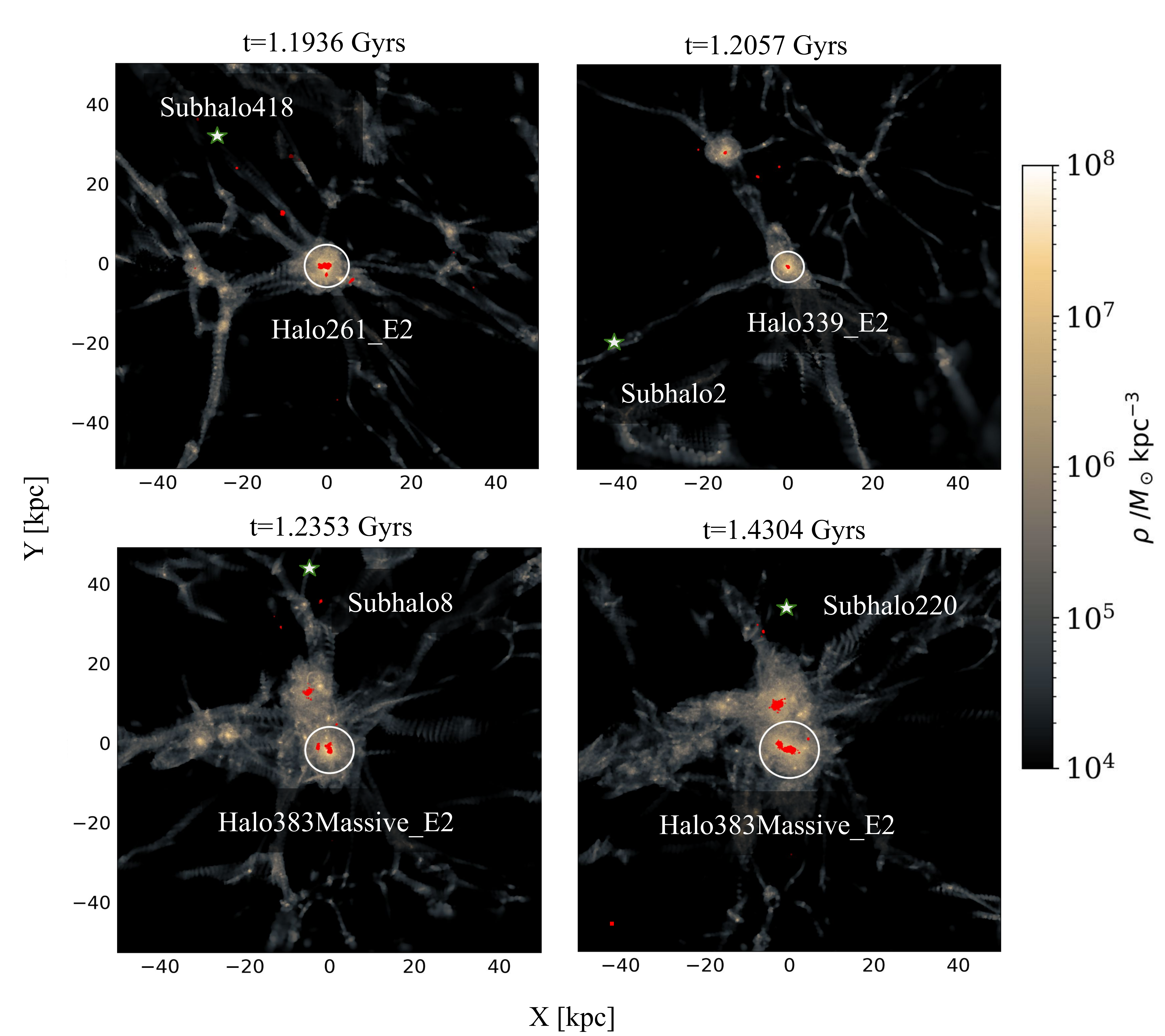}
    \caption{The locations of Subhalo418, Subhalo2, Subhalo8 and Subhalo220 with respect to their main haloes at the times the subhaloes quench, with dark matter density in the background. The red dots indicate the stellar component of the main haloes (selected at $z=0$), the white circles mark $r_{200}$ for the main progenitor, while the stars mark the location of the subhaloes. None of the subhaloes is close to a more massive dwarf when they quench. Furthermore, they all quench at around the same time -- a redshift of $z \sim 4$, corresponding to the epoch of reionisation quenching \citep[see e.g.][]{agertz2020edge,rey2020edge}.}
    \label{fig:quench.png}
\end{figure*}

We have shown that there is significant scatter in the SMZR trajectories of isolated EDGE2 dwarfs below $M_* \sim 10^5\,\mathrm{M}_\odot$, corresponding to the plateau region of the SMZR  (Fig.~\ref{fig:smzr_feh_time}). This scatter is primarily driven by variations in density and merger-driven metal dilution -- processes that operate independently of environment. However, in the isolated systems we have studied so far, such scatter can only be preserved if star formation is truncated early enough. While reionisation quenching could, in principle, produce this effect, even our lowest-mass isolated dwarfs (Halo1445\_E2 and Halo1459\_E2) quench at stellar masses ($M_* \sim 10^5$\,M$_\odot$) that are too high to contribute to the SMZR plateau. This suggests that even low-mass dwarfs, with $M_{200} \sim 10^9$\,M$_\odot$, require environmental quenching if they are to contribute to the plateau.

The above means that -- if our EDGE2 simulations are representative of real dwarfs -- then most dwarf galaxies in the plateau must inhabit halos with redshift zero pre-infall masses $M_{200} < 10^9$\,M$_\odot$. These quench with $M_* < 10^5$\,M$_\odot$ in the plateau region due to reionisation. In this section, we use dwarfs-of-dwarfs drawn from our EDGE2 suite to study these lower-mass dwarfs and to examine whether environmental effects that act only on satellite dwarfs can also contribute to the scatter in the plateau. 

\subsubsection{EDGE2 dwarfs-of-dwarfs in the SMZR plateau}

In Fig.~\ref{fig:mzr_subhalos}, we show the SMZR trajectories of four subhaloes drawn from our EDGE2 simulations using the criteria in \S\ref{sec:method}. The SMZR trajectories are calculated as in Fig.~\ref{fig:smzr_feh_time}. Similarly to our more massive, isolated, EDGE2 dwarfs, the SMZR trajectories for our dwarfs-of-dwarfs are highly stochastic. Comparing their masses to the main EDGE2 haloes at $z=0$, the subhaloes are $1$–$2$ orders of magnitude less massive, with $M_{\rm DM}(r_{\rm max}) \sim 1.9\times10^6$– $6.9\times10^7~\mathrm{M_\odot}$, in contrast to $M_{\rm DM}(r_{\rm max}) \sim 0.46\times10^9$–$3.12\times10^9~\mathrm{M_\odot}$ for the isolated EDGE2 dwarfs. Their pre-infall halo masses, $M_{200}$, range from $9.2\times10^7$ to $3.15\times10^8~\mathrm{M_\odot}$ (see Table~\ref{tab:halo_properties}). 

At these low masses, all of our EDGE2 subhaloes are reionisation quenched. This is shown in the bottom panel of Fig.~\ref{fig:mzr_subhalos} and Fig.~\ref{fig:quench.png}. In the bottom panel of Fig.~\ref{fig:mzr_subhalos}, we see that all subhaloes form their last stars by $t<1.4$ Gyr, corresponding to $z \sim 4.3$. In Fig.~\ref{fig:quench.png}, we see that at the time of quenching, all EDGE2 subhaloes are far away from any larger host galaxy. The quenching time for all subhaloes is similar and corresponds to the epoch of reionisation quenching, which occurs in EDGE at around a redshift of $z \sim 4$ \citep[e.g.][]{agertz2020edge,kim2026edge}. As a result of this early truncation of star formation, these low-mass dwarfs naturally populate the SMZR plateau, with a scatter inherited from their prior evolutionary history. Some of this scatter owes to the same physics that impacted our isolated dwarfs: density and merger-induced dilution. However, there are two additional sources of scatter that impact our EDGE dwarfs-of-dwarfs. We discuss these, next.

\subsubsection{Pollution}
Notice that the initial mean metallicity of our EDGE2 subhaloes is higher than that of our isolated EDGE2 dwarfs, with all dwarfs-of-dwarfs beginning their motion through the SMZR plane above ${ \langle \rm[Fe/H]\rangle}$ $\sim -4$, as compared to ${\langle \rm[Fe/H]\rangle}$ $\sim -7$ for our isolated dwarfs (compare Figs. \ref{fig:smzr_feh_time} and \ref{fig:mzr_subhalos}). Immediately prior to the onset of star formation, the mean gas-phase metallicities within $r_{\mathrm{max}}$ are $\mathrm{\langle[Fe/H]\rangle_{gas}} = -4.01$ (Subhalo418), $-3.45$ (Subhalo2), $-4.04$ (Subhalo8), and $-4.41$ (Subhalo220). Thus, in all cases, the gas is already enriched before the first star formation event.

The above pre-enrichment pollution is further evidenced by the relative timing of the first star formation. In the isolated main haloes, star formation begins earlier: at $t = 0.28$ Gyr (Halo383\_Massive\_E2),  $0.54$ Gyr (Halo261\_E2), and $0.67$ Gyr (Halo339\_E2). In contrast, the subhaloes form their first stars later, at $t = 0.76$--$0.96$ Gyr. The subhaloes therefore begin forming stars approximately $\sim 0.1$--$0.5$ Gyr after the onset of star formation in the main haloes. This delay provides sufficient time for the surrounding environment to become chemically enriched (see also the bottom panel of Fig. \ref{fig:smzr_feh_time}, where the metallicity of the main haloes rapidly evolves in the first 100\,Myr). The subhaloes therefore evolve within a chemically pre-enriched medium.

Pollution provides a second potential explanation for the low-metallicity floor of the plateau that is environment dependent. If fully isolated low-mass dwarfs (not studied here) are quenched by reionisation in $<100$\,Myrs, then they will retain their initial low metallicity, causing the floor in the plateau to be lower for isolated dwarfs than for satellites. We will discuss this further in \S\ref{section:discussion}.

\begin{figure*}
  \centering
  \includegraphics[width=0.8\linewidth]{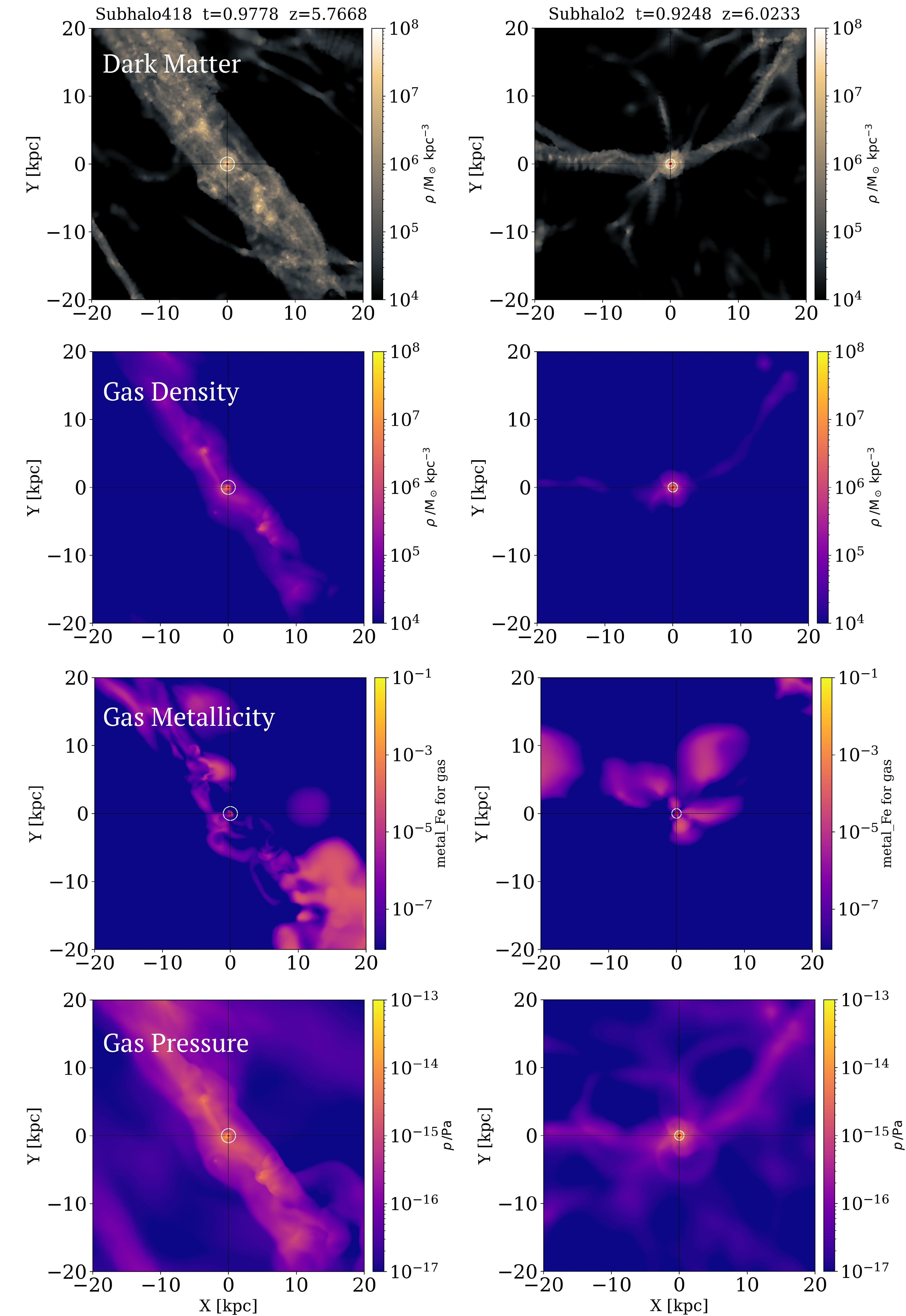}
  \caption{A comparison of a confined (left; Subhalo418 from Halo261\_E2) and a non-confined (right; Subhalo2 from Halo339\_E2) subhalo. The top row shows the dark matter density at $z=5.7$ for Subhalo418 and $z=6.1$ for Subhalo2, chosen to be times when the two subhaloes are enriching at different rates. The white circles mark $r_{\mathrm{max}}$ for the subhaloes. The second row shows the gas density at this same time. The third row shows a view of the iron mass fraction. Finally, the fourth row shows the gas pressure. Notice that the confined Subhalo418 forms at the centre of a dense filament of dark matter and gas with high gas pressure that confines its metal rich outflows. This leads to faster enrichment per unit stellar mass formed. By contrast, Subhalo2 lies at the intersection of much weaker filamentary structures that are narrower than the $r_{\rm max}$ of this subhalo. As a result, this subhalo is not confined, its metals more easily escape, and it enriches more slowly.}
  \label{fig:six_images}
\end{figure*}

\subsubsection{Confinement}

In this section, we show that there is one final source of scatter that impacts the SMZR in the plateau region: confinement. This occurs when the CGM surrounding a dwarf prevents its metal-rich outflows from escaping, causing it to enrich faster per unit stellar mass formed (see \S\ref{section:methods_definitions}).

Fig. \ref{fig:six_images} shows the dark matter density, gas density, gas metallicity and gas pressure for an example of a confined subhalo (Subhalo418 in Halo261\_E2; left column) as compared to an unconfined subhalo (Subhalo2 in Halo339\_E2; right column). The plots are shown at $z=5.7$ for Subhalo418 and $z=6.1$ for Subhalo2, chosen to be times when the two subhaloes are enriching at different rates, as can be seen in Fig. \ref{fig:mzr_subhalos}. Notice that at these times, both subhaloes remain isolated (see Fig. \ref{fig:quench.png}). The top row in Fig. \ref{fig:six_images} shows the dark matter density. Notice that the confined Subhalo418 forms at the centre of a dense filament of dark matter and gas. By contrast, Subhalo2 lies at the intersection of much weaker filamentary structures that are narrower than the $r_{\rm max}$ of this subhalo (marked by the white circle). The second row shows the gas density at this same time, showing high gas density for Subhalo418 as compared to Subhalo2. The third row shows the iron mass fraction, which demonstrates that the outflows for Subhalo418 covers a smaller spatial volume as compared to Subhalo2. Finally, the bottom row shows the gas pressure, which is higher in the surrounding filamentary region for Subhalo418 as compared to Subhalo2. This confining medium leads to more metal rich material being retained in Subhalo418 and, therefore, a faster enrichment per unit stellar mass than Subhalo2. 

To quantify the impact of confinement, we calculate the fraction of gas with a ram pressure that exceeds the environmental pressure of its surrounding medium, and the gas escape fraction, for Subhalo2 and Subhalo418. The environmental (confining) thermal pressure, $P_{\rm env}$, is calculated in a thin spherical shell spanning $0.45\,r_{\max} \le r \le 0.55\,r_{\max}$. The ram pressure of the outflow, $P_{\rm ram}$, is computed for gas with positive radial velocity within $r_{\max}$ as $P_{\rm ram}=\rho v_r^2$. We take the mass-weighted median of the ram pressure, thereby tracing the characteristic ram pressure experienced by the bulk of the outflowing gas mass. The degree of confinement is quantified by comparing $P_{\rm ram}$ and $P_{\rm env}$, with $P_{\rm ram}>P_{\rm env}$ indicating that the outflow locally overcomes its confining medium. 

\begin{figure*}
  \centering
  
  \includegraphics[width=1.05\linewidth]{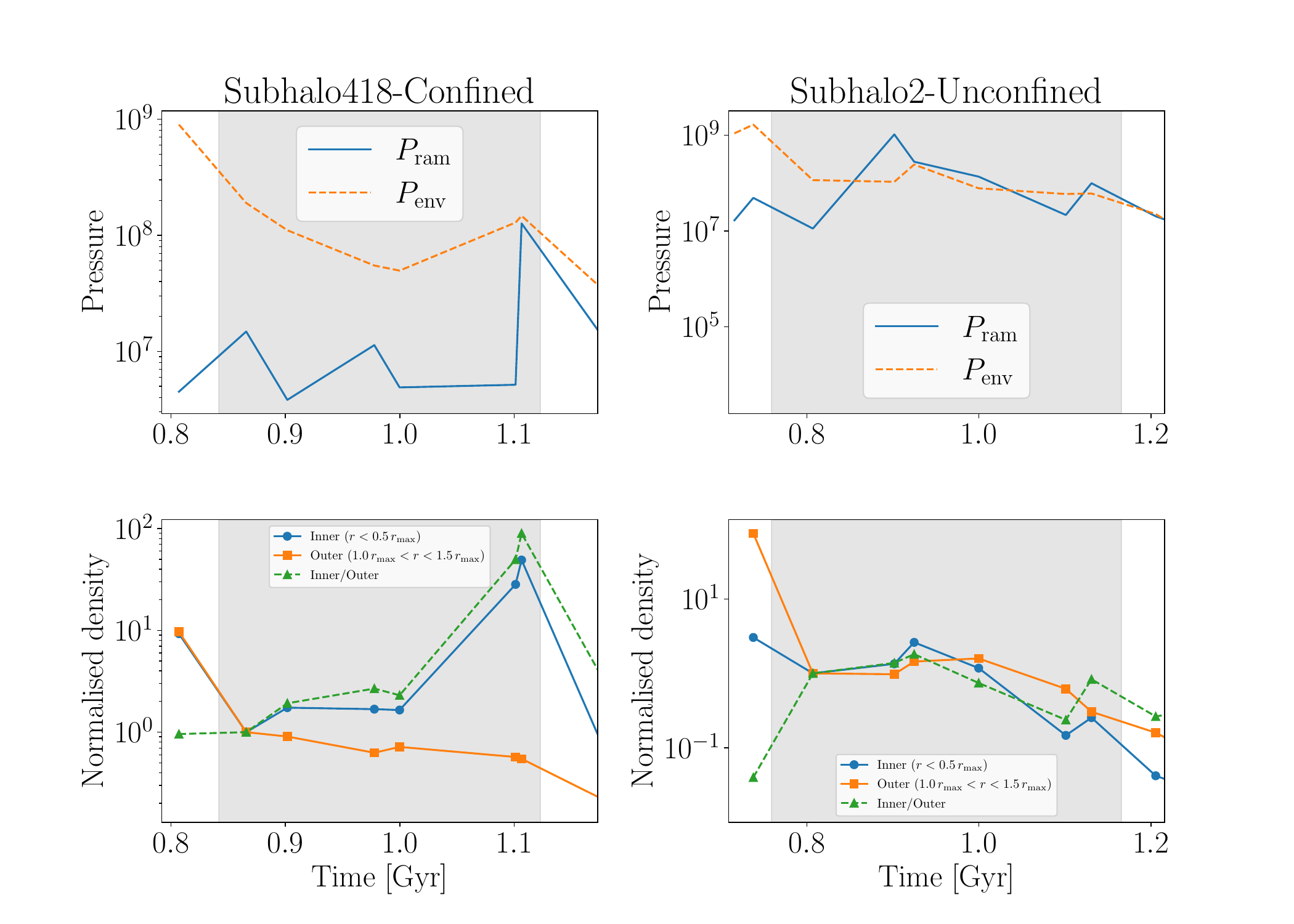}
  
  \vspace{-5mm}
  \caption{Time evolution of the ram pressure ($P_{\rm ram}$) and environmental pressure ($P_{\rm env}$) for two subhaloes: Subhalo418 (left: confined) and Subhalo2 (right: unconfined). {\bf Top row:} The evolution of $P_{\rm ram}$ (solid) and $P_{\rm env}$ (dashed), where the shaded region indicates the time window over which motion through the SMZR (Fig. \ref{fig:mzr_subhalos}, bottom panel) takes place. {\bf Bottom row:} Time evolution of the normalised gas density in the inner ($r < 0.5\,r_{\rm max}$; solid blue line with circle markers) and outer ($1.0\,r_{\rm max} < r < 1.5\,r_{\rm max}$; solid orange line with square markers) regions, together with their ratio (dashed green line with triangle markers).}
  \label{fig:pressure_density_confinement.pdf}
\end{figure*}

Fig. \ref{fig:pressure_density_confinement.pdf} (top row) shows $P_{\rm ram}$ and $P_{\rm env}$ as a function of time for Subhalo418 (confined) and Subhalo2 (unconfined). The shaded region in the figure indicates the time duration of the star formation for the subhaloes. The bottom row shows the time evolution of the gas density in radial shells, as marked. As can be seen, in Subhalo418, $P_{\rm ram} < P_{\rm env}$, i.e. the gas cannot escape. Indeed, the gas density within $0.5 r_{\rm max}$ increases with time (bottom panel), while the outer gas mass declines. This demonstrates that the gas -- enriched by prior star formation -- is retained, driving faster metal enrichment. By contrast, in Subhalo2, $P_{\rm ram}>P_{\rm env}$ for a substantial portion of the time evolution, while the gas mass at all radii continually declines. This means that the metal enriched gas is leaving the system, leading to slower enrichment.  Together, these diagnostics demonstrate that environmental pressure plays a key role in regulating outflow confinement and mass loss, with confined systems retaining gas more effectively, and thereby enriching faster, than their unconfined counterparts.

\subsubsection{Tidal effects on EDGE2 dwarfs-of-dwarfs}
\label{section:dwarftides}
\begin{figure}
    \centering
      \includegraphics[width=\linewidth]{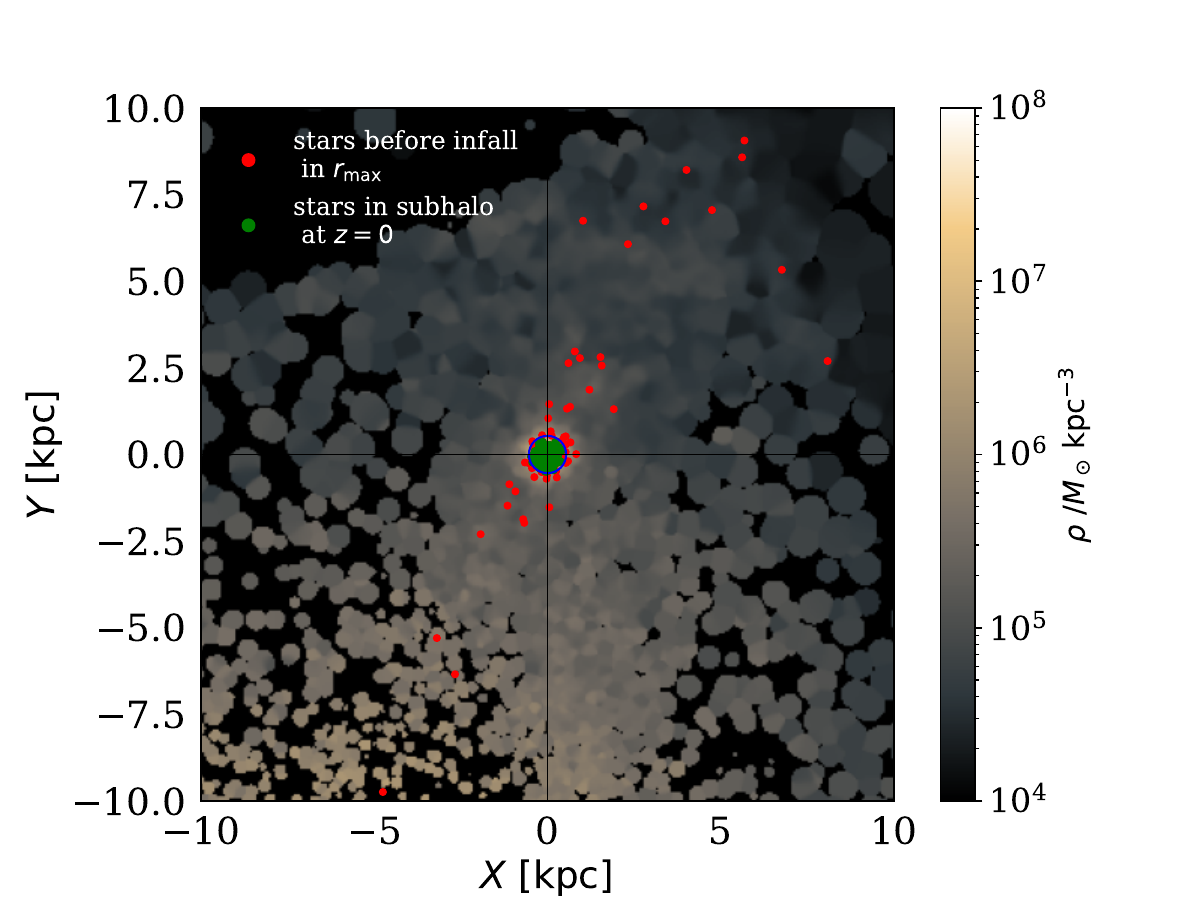}
      \caption{A subhalo in EDGE2 (Subhalo220) tidally disrupts on infall to its host dwarf. The red points mark stars within $r_{\mathrm{max}}$  before infall; the green points mark stars within $r_{\mathrm{max}}$ at $z = 0$. The blue circle, centered at (0,0) is the $r_{\mathrm{max}}$ at z=0. The dark matter background has been plotted, selecting the dark matter particles within $r_{200}$ before infall.
      The tidal field in this simulation is much weaker than for real dwarfs orbiting the MW. Nonetheless, we can still see the clear formation of a stellar tidal stream. This drives scatter in the SMZR similarly to that seen for real tidally disrupting dwarfs in the MW (\S\ref{section:results/tides}), but with a much smaller magnitude (a ${\sim}20$\% reduction in $M_*$).}
    \label{fig:220_rmax_tides.png}
\end{figure}

Finally, in this section we investigate the potential importance of tidal mass loss for our EDGE2 subhaloes. We caution that tidal effects will be much weaker in the low density environment of our EDGE2 simulations as compared to the MW. Nonetheless, one of our subhaloes, Subhalo220 did experience some stellar mass loss. We show this in Fig.~\ref{fig:220_rmax_tides.png}. This shows stars selected to be within $r_{\rm max}$ before infall to its larger host dwarf (red) and those within $r_{\rm max}$ after infall (green). Tidal tails are clearly visible. However, the overall impact on the stellar mass is small, with $M_*(<r_{\rm max})$ decreasing from $6.63\times10^4\,M_\odot$ (with a mean stellar metallicity of ${\rm \langle[Fe/H]\rangle} = -2.34$) before infall to $5.30\times10^4\,M_\odot$ (with ${\rm \langle[Fe/H]\rangle} = -2.29$) at $z=0$. This fall of $\sim 20\%$ shifts Subhalo220 in the SMZR in a similar direction to the real data for e.g. Crater II (\S\ref{section:results/tides}), but -- as is the case most MW dwarfs -- the effect is too small to significantly contribute to the observed scatter in the plateau.

\section{Discussion}
\label{section:discussion}
\subsection{Tides as the origin of the plateau}

We have shown that, while tides can drive outliers in the SMZR, extreme stellar mass loss is required to produce deviations large enough to explain the plateau. Accounting for tidal stripping from MW, we found four galaxies in the strong tides regime ($r_t/r_{1/2} \le 1$) that meet this requirement -- Tucana III, Crater II, Antlia II and Sagittarius (see Fig. \ref{fig:tidess.png}). Out of this subset, only two galaxies, Tucana III and Sagittarius, have significantly shifted in the SMZR due to tides. Crater II and Antlia II have shifted, but not enough to become noticeable outliers (c.f. similar arguments in \citealt{riley2025auriga}). The rest of the MW dwarfs are in the weak ($1 < r_t/r_{1/2} \le 3$) or very weak ($r_t/r_{1/2} > 3$) tides regime, and so will have moved even less in the SMZR. Only one of the dwarfs, Tucana IV, is expected to be tidally affected by LMC. However, no conclusive evidence has been found for significant tidal stripping of this dwarf, which is required if it is to move substantially in the SMZR plane. Thus, we conclude that tides are unlikely to explain the majority of the SMZR plateau. We further confirmed this by studying tidal effects on dwarfs-of-dwarfs in EDGE2, showing that their motion in the SMZR, similar to the real MW dwarfs, is minimal (see Fig. \ref{fig:220_rmax_tides.png}).

Our analysis does rest, however, on $r_t/r_{1/2}$ being a fair predictor of tidal influence. We have shown here that $r_t/r_{1/2}$ does correlate well with the presence of detectable tidal tails in the MW dwarfs (Fig. \ref{fig:tidess.png}). But, we caution that it has known limitations. Firstly, orbital histories can be complex and not well-represented by a single measurement today \citep[e.g.][]{lux2010}. \citet{2022MNRAS.510.2186G} use simulated satellite dwarfs drawn from the APOSTLE simulations to show that galaxies on tidally benign orbits today (i.e. in the weak or very weak tidal regime according to $r_t/r_{1/2}$) can nonetheless have experienced significant tides in their past. Such galaxies are, however, rare and so unlikely to be sufficient to explain the whole plateau. Secondly, significant stellar mass can be stripped away at low surface brightness being, therefore, hard to detect today through visible tidal streams \citep{2022MNRAS.510.2186G,shipp2023streams,riley2025auriga}. However, to lose significant mass at low surface brightness, isolated dwarf galaxies must have originally had significant stellar mass locked up in their low surface brightness outskirts \citep[e.g.][]{goater24}. If this outer stellar mass is below current surface brightness detection limits, then it will not contribute to the SMZR -- for isolated or satellite dwarfs -- and cannot, therefore, explain the plateau. We are drawn inexorably back to the conclusion that tides can contribute to the plateau but not fully explain it.

\subsection{The emergence of the SMZR plateau}
We have shown that at early times, below $M_* < 10^5$\,M$_\odot$, our simulated EDGE2 dwarfs trace a complex and stochastic path through the SMZR (Figs. \ref{fig:smzr_feh_time} and \ref{fig:mzr_subhalos}). Above this stellar mass, they move along the canonical SMZR. Thus, if dwarfs quench at low stellar mass, their location on the SMZR will `freeze-in', explaining the plateau and its observed scatter. Our lightest isolated dwarfs (with $M_{200} \sim 10^9$\,M$_\odot$) quench through reionisation at too high a stellar mass ($M_* \sim 10^5$\,M$_\odot$) to explain the SMZR plateau. However, they could contribute to the SMZR plateau if quenched by early infall to a larger host galaxy. By contrast, our lower mass dwarfs-of-dwarfs in EDGE2 (that have $M_{200} \sim 10^8$\,M$_\odot$; Table \ref{tab:halo_properties}) are quenched by reionisation at low enough stellar mass to naturally populate the plateau (Fig. \ref{fig:mzr_subhalos}).

We studied several mechanisms that can drive scatter in the low mass SMZR. We showed that the central density of dwarfs determines their instantaneous star formation rate, and therefore their rate of metal enrichment (Figs. \ref{fig:c_feh_density_grid} and \ref{fig:sfh.pdf}). Since the density evolution of dwarfs depends on their assembly history, this naturally drives stochasticity in the SMZR. We showed, further, that additional scatter is induced by merger-induced dilution (Fig. \ref{fig:dilution.png}) and by the impact of confinement by the CGM (Figs. \ref{fig:six_images}, \ref{fig:pressure_density_confinement.pdf}). Pollution -- the pre-enrichment of gas by a nearby more massive galaxy --also plays a role in our EDGE subhaloes, causing them to begin their journey through the SMZR at a higher initial metallicity (Fig. \ref{fig:mzr_subhalos}). Interestingly, most of these sources of scatter in the SMZR are not unique to satellite dwarfs: they can act on dwarfs in both high and low density environments.

Given the above, we predict that the plateau and its scatter will be universal and not a special property of satellites. However, if very low mass isolated dwarfs quench via reionisation in $<100$\,Myrs, then they could lead to a lower metallicity floor for the plateau in voids as compared to denser environments. Quantitatively testing this requires simulations of isolated dwarfs at low mass. We defer this study to future work.

\subsection{Connection to previous theoretical and observational work}

\subsubsection{Confinement}

The importance of confinement for dwarf galaxy evolution has been explored in a range of idealised and cosmological studies. Wind-tunnel experiments and moving-box simulations by \citet{williamson2018chemodynamics} demonstrated that external thermal and ram pressure can suppress the expansion of supernova-driven outflows in dwarf galaxies, enhancing metal retention even in shallow potential wells. Our results extend this picture to a fully cosmological context, showing that similar confinement effects arise naturally in filamentary environments without the need for a massive host halo.

Recent cosmological simulations and CGM studies further support this interpretation. Analyses of dwarf galaxies in large-volume simulations have found that a substantial fraction of metals produced by dwarfs reside in the warm and ionised CGM rather than in the stellar component \citep[e.g.][]{tumlinson2017circumgalactic,zheng2023comprehensive,piacitelli2025marvelous}. This metal-rich CGM can act as both a temporary reservoir and a source for subsequent re-accretion, effectively coupling CGM pressure to long-term chemical evolution. In EDGE2, confined systems appear to trap metals in the inner halo, enabling efficient recycling on short timescales, whereas unconfined systems lose metals to larger radii or to the intergalactic medium.

These findings are consistent with recent high-resolution dwarf galaxy simulations (e.g. FIRE and NIHAO), which show that bursty star formation and strong feedback alone are insufficient to explain the full scatter of the SMZR, unless differences in metal recycling and retention are also accounted for \citep{ma2016origin}. Detailed analyses of metal flows in simulated dwarfs demonstrate that a substantial portion of metals ejected from the ISM can be reaccreted later, with the efficiency of this recycling influencing the final stellar metallicity \citep{christensen2018tracing}. 

Together, these results indicate that both the total retention of metals in the halo and the timescale for recycling back into star-forming regions are critical determinants of the SMZR scatter. Our identification of environmental confinement by the CGM as a regulator of metal escape and recycling therefore adds a complementary piece to this existing literature: where ambient pressure suppresses metal escape, retention and recycling are enhanced, leading to a higher stellar metallicity at a fixed stellar mass. This places the role of confinement alongside internal mixing and feedback patterns as a key contributor to the diversity of chemical enrichment histories seen in simulations and observations of dwarf galaxies.

\subsubsection{Comparison with literature simulations}

Most simulations in the literature predict a continued decline in metallicity below $M_* \sim 10^5\,{\rm M_\odot}$, with little intrinsic scatter \citep[e.g.][]{maccio2017edge,revaz2018pushing,wheeler2019therefore,applebaum2021ultrafaint}. This contrasts with our findings here in which the scatter in the plateau naturally emerges. In this section we discuss the reasons for this apparent discrepancy.

In general, these differences are more likely driven by numerical resolution, subgrid-model choices, and environment, all of which influence the balance between metal production and the retention of those metals for subsequent generations of star formation. 

Metal production depends on the adopted stellar yields and IMF, while retention depends on the depth of the gravitational potential, the surrounding environment, and how feedback mechanisms regulate outflows and recycling.  Thus, simulations sharing broadly similar physical ingredients can predict different early enrichment histories if their implementations alter this balance. Previous studies have similarly highlighted yields and feedback-regulated enrichment as possible explanations for the low metallicities of simulated faint dwarfs, e.g. FIRE-2 \citealt{wheeler2019therefore}; NIHAO \citealt{maccio2017edge}; and Marvel/Justice League \citealt{applebaum2021ultrafaint,azartash2024feedback}).

Our EDGE2 simulations reach a mass and spatial resolution sufficient to resolve the impact of individual supernova explosions and to model low-mass dwarfs with $M_{200} < 10^9$ M$_\odot$, populating the plateau. Following their time evolution through the SMZR plane has allowed us to identify both how they reach plateau metallicities and how scatter develops at $M_* < 10^5 \rm M_\odot$. Variations in the local star formation history, merger history and circumgalactic environment allows the coupled effects of these processes, resolved within high-resolution radiation-hydrodynamical framework of EDGE2 to generate the stochastic enrichment histories required to populate the observed plateau. The resulting plateau and its scatter therefore depend on the balance between enrichment, metal loss, and dilution before quenching. Differences in numerical resolution and in the implementation and timing of these processes provide plausible explanations for the discrepancy with previous simulations. However, establishing their relative contributions requires controlled comparisons between simulation suites and is beyond the scope of this work.

In addition, we find that these low mass dwarfs are primarily responsible for populating the plateau, which explains why similar results were not reported in our own prior work with EDGE2, since this did not study dwarfs-of-dwarfs \citep{10.1093/mnras/staf1058}. Some lower mass dwarfs-of-dwarfs were presented from the EDGE1 suite of simulations in \citet{taylor2025emergence}. They also saw scatter emerging naturally in the plateau region (see their Figure 1). However, this was not the focus of that paper and so the scatter was not discussed (Note that the mean metallicity of EDGE1 dwarfs is $\sim 0.5$\,dex lower than EDGE2 due to the improved chemical modelling in EDGE2; see \citealt[][]{10.1093/mnras/staf1058} for further details).

An alternative enrichment pathway to the plateau is demonstrated by MEGATRON \citep{rey2025megatron}, where Pop~III pair-instability supernovae (PISNe) play a central role. In these simulations, a Lyman--Werner background (LWB) associated with the proto-Milky Way environment delays star formation until haloes reach masses of $\sim10^7\,{\rm M_\odot}$, allowing them to retain some of the resulting ejecta.
Approximately $78\%$ of their faint dwarfs populate the observed metallicity plateau, while $\sim22\%$ form a lower-metallicity tail extending below $\langle[\mathrm{Fe/H}]\rangle\lesssim-3$. The resulting metallicity distribution is therefore strongly influenced by the treatment of Pop~III enrichment and stochastic sampling of the Pop~III IMF. This differs from EDGE2, where a low-mass plateau emerges without modelling Pop~III stars.

The above highlights how sensitive the smallest galaxies are to a whole host of physics from star formation and feedback to Pop III, environment, and the LWB. All of these physics will play a role in shaping the plateau. We discuss these caveats in more detail, next.

\subsection{Caveats in interpreting the results}
While our simulations identify a plausible physical origin for the low-mass plateau in the SMZR, there are several important limitations that should be kept in mind when interpreting our results. We discuss these, next.

Firstly, we adopt a fixed \citet{kroupa2001variation} IMF throughout, and do not explore a metallicity-dependent or top-heavy IMF, which \citet{EDGE2Imf} showed can itself enrich low-mass dwarfs and contribute to the plateau. We would expect a top-heavy IMF at low stellar mass to shift our tracks upward in $\langle \mathrm{[Fe/H]} \rangle$ without removing scatter. Our proposed mechanisms for populating the plateau in the paper: density-regulated enrichment, merger-induced dilution, and CGM confinement, are therefore best understood as operating in addition to, rather than instead of, any IMF-driven contribution. 

Secondly, we do not include AGN feedback, cosmic rays, or magnetic fields. These processes could plausibly affect feedback regulation in galaxies within the plateau regime, and we flag their omission as an open uncertainty rather than one we can currently bound.

Thirdly, we do not implement an explicit Pop~III model, instead adopting an initial oxygen metallicity floor ($Z_{\rm O} = 10^{-3}\,\mathrm{Z}_\odot$ (see \S\ref{sec:method}). Although comprehensive Pop~III modeling remains necessary to trace pristine star formation, the plateau in our simulations emerges naturally without invoking any Pop~III or other exotic physics. As such, we expect the mechanisms we discuss here to work alongside any additional impact of Pop~III.

Fourthly, we assume a uniform, time-dependent, UV background taken from \citet{faucher2020cosmic}. Variations in the timing or spatial inhomogeneity of reionisation could alter the onset of quenching, introducing additional scatter and shifting the morphology of the plateau.

Fifthly, we do not impose LWB in our simulations. The LWB, comprising sub-ionizing radiation at 11.2-13.6 eV, can photodissociate molecular hydrogen ($\text{H}_2$) and thereby suppress cooling and star formation in low-mass haloes \citep[e.g.][]{wise2007suppression,brown2026lyra}. \citet{brown2026lyra} showed that a sufficiently strong global LWB at $z>7$ can raise the critical halo mass for galaxy formation to $M_{200} \sim 10^8\, \rm{M}_\odot$, comparable to the lowest-mass systems in our plateau population (e.g. Subhalo418). However, the impact of an external LWB depends strongly on local gas conditions and molecular self-shielding. Indeed, \citet{wise2007suppression} found that $\mathrm{H}_2$ cooling can remain effective even under intense LWB fields owing to self-shielding and rapid $\mathrm{H}_2$ reformation in dense shocked gas. Such effects may be particularly relevant for systems such as Subhalo418, which forms within a dense, high-pressure filament. Quantifying the interplay between an inhomogeneous LWB, self-shielding, and local radiative feedback is beyond the scope of this work and will be explored in future studies.

Sixthly, our statistical sample of simulated dwarfs is limited, comprising eight massive dwarfs that pass through the plateau (unless environment quenching were to freeze them in), and four dwarfs-of-dwarfs that actually populate the plateau at $z=0$. This means that we are not able to quantitatively study, for example, whether we truly capture the scatter in the plateau in detail. Ideally, we would also model the lower mass dwarfs in isolation to study whether the plateau extends to lower metallicity for isolated dwarfs. We will expand on all of these themes in future work.

\section{Conclusions}
\label{section:conclusions}
We have studied the origins of the `plateau' in the SMZR -- a region of increased scatter below $M_* \sim 10^5$\,M$_\odot$ that remains unexplained. Using both data for MW satellite dwarfs, and galaxies drawn from the high-resolution radiation--hydrodynamical EDGE2 simulations, we explored whether the following effects  -- tidal stripping, quenching, dilution, pollution and confinement -- are sufficient to fully explain the plateau. Our key findings are as follows:

\begin{enumerate}
  \item Tidal stripping can produce rare outliers in the SMZR but cannot be the dominant explanation for the SMZR plateau or its scatter.

  \item Below $M_* < 10^5$\,M$_\odot$, our simulated EDGE2 dwarfs trace a complex and stochastic path through the SMZR. Above this stellar mass, they move along the canonical SMZR.

  \item The above stochasticity in our simulated SMZR trajectories arises from a combination of density-regulated star formation, merger-induced dilution, and circumgalactic confinement.
  
  \item Low mass dwarfs ($M_{200} \sim 10^8$\,M$_\odot$) are quenched by reionisation in the plateau region, directly explaining the plateau and its scatter. Higher mass dwarfs ($M_{200} \sim 10^9$\,M$_\odot$) are also quenched by reionisation, but at a stellar mass ($M_* \gtrsim 10^5$\,M$_\odot$) that places them outside the plateau. As such, these dwarfs can only contribute to the plateau if they are quenched before reionisation by infall to a larger host galaxy.
  
  \item The apparent metallicity floor in the plateau region (${\langle \rm [Fe/H]\rangle} \sim -3$) may be explained by very rapid early enrichment. All of our EDGE2 dwarfs reach this metal floor in less than 100\,Myrs. For satellite dwarfs, pollution can also play a role. All of our dwarfs-of-dwarfs are pre-enriched to ${\langle \rm [Fe/H]\rangle} \sim -4$ prior to star formation by their nearby host. Like the isolated dwarfs, they then rapidly self-enrich to ${\langle \rm [Fe/H]\rangle} > -3$ once star formation begins.
  
  \item Since the SMZR plateau arises from natural stochasticity in the rate of chemical enrichment of the lowest mass dwarfs, we predict that it will be present in all environments. Its low metallicity floor may, however, show some environmental dependence. If the very smallest isolated dwarfs quench in less than 100\,Myrs, then we predict that they will extend to lower metallicities than any known satellite.

\end{enumerate}

\section*{Acknowledgements}
We thank Dr.~Kai Wang, Prof.~Alex Ji, and Dr.~Alex Riley for valuable discussions that improved this work.
AC acknowledges the support from UKRI Science and Technology Facilities Council (STFC) grant ST/Y509619/1. JIR acknowledges support from STFC grants ST/Y002865/1 and ST/Y002857/1. This work used the DiRAC@Durham (cosma6) facility, managed by the Institute for Computational Cosmology on behalf of the STFC DiRAC HPC Facility (\url{www.dirac.ac.uk}). The equipment was funded by BEIS capital funding via STFC capital grants ST/P002293/1, ST/R002371/1, and ST/S002502/1, Durham University, and STFC operations grant ST/R000832/1. This work also used the DiRAC Data Intensive service~(DIaL3) at the University of Leicester, managed by the University of Leicester Research Computing Service on behalf of the STFC DiRAC HPC Facility~(\url{www.dirac.ac.uk}). The DiRAC service at Leicester was funded by BEIS, UKRI and STFC capital funding and STFC operations grants. DiRAC is part of the UKRI Digital Research Infrastructure. OA acknowledges support from the Knut and Alice Wallenberg Foundation, the Swedish Research Council (grant 2025-04892), the Swedish National Space Agency (SNSA Dnr 2023-00164), the LMK Foundation, and eSSENCE, a Swedish strategic research programme in e-Science. MO acknowledges funding from the European Research Council (ERC) under the European Union’s Horizon 2020 research and innovation programme (grant agreement No.~852839). EPA acknowledges support from NASA ATP grant 80NSSC24K0935. ON is supported by funding from the European Union Horizon Europe research and innovation programme under the Marie Sk\l{}odowska--Curie grant agreement no. 101209580 ({CWEBDWARFS}).

\section*{Data Availability}
Data is available upon reasonable request to the authors.



\bibliographystyle{mnras}
\bibliography{references} 


\appendix

\section{Early Enrichment and Flat Metallicity in Halo383\_Massive\_E2}

\label{section:appendix_383}
\begin{figure*}
    \centering
    \includegraphics[width=1\linewidth]{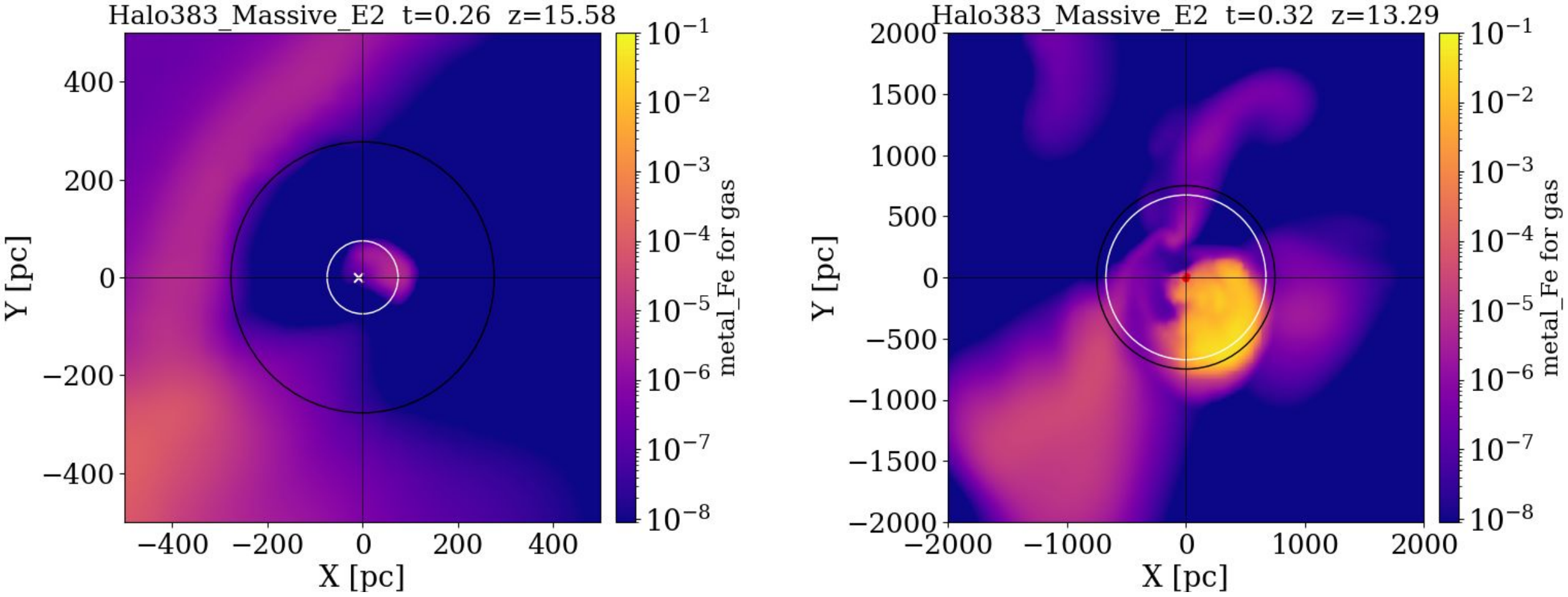}
    \caption{Projected gas-phase iron mass fraction  maps of Halo383\_Massive\_E2 at two early evolutionary stages. {\bf Left:} Prior to the formation of stars above our metallicity cut ([Fe/H] $>-7$; $t=0.2563\,\mathrm{Gyr}$; $z=15.58$), showing low but non-zero metal enrichment within the central region. The white cross shows a star with [Fe/H] $\sim$ -8.21. {\bf Right:} At the onset of the first star formation above our metallicity cut ($t=0.3206\,\mathrm{Gyr}$, $z=13.29$). The red dots denote newly formed stars at the halo centre, coincident with a centrally concentrated, metal-rich gas component. The colourbar indicates gas iron mass fraction, highlighting early, rapid, chemical enrichment before and during the first epoch of star formation. The black and white circles mark the virial radius, $r_{200}$, and $r_{\max}$, respectively.}
    \label{fig:383_metal.pdf}
\end{figure*}

In this Appendix, we explore the apparently distinct early chemical evolution of our most massive EDGE2 dwarf -- Halo383\_Massive\_E2. Recall from Fig. \ref{fig:smzr_feh_time} that, unlike all other EDGE2 dwarfs, when considering stars above our metallicity cut of [Fe/H] $>-7$, Halo383\_Massive\_E2 starts out at ${\rm \langle[Fe/H]\rangle}$ $\sim -3$ and evolves little in its mean metallicity over its first $\sim 1$ Gyr of chemical evolution.
The reason for the initially high metallicity of Halo383\_Massive\_E2 is significant, rapid, star formation below our metallicity cut. Fig. \ref{fig:383_metal.pdf} shows the gas-phase iron mass fraction before (left) and after (right) star formation above our metallicity cut of [Fe/H] $>-7$. As can be seen, prior to star formation above our metallicity cut, there is already some metal enrichment. At the onset of star formation above our metallicity cut, enrichment proceeds very rapidly, causing the dwarf to appear to instantly reach a mean metallicity of ${\rm \langle[Fe/H]\rangle} \sim -3$. 
The reason for a flat early metallicity evolution in Halo383\_Massive\_E2 is that metals efficiently escape the galaxy at these early times. To quantitatively test this, we measured $P_{\rm ram}$ and $P_{\rm env}$ as a function of time, as in Fig. \ref{fig:pressure_density_confinement.pdf}. Shortly after the first few hundred Myrs, this ratio increases beyond unity, indicating that metal rich gas can escape. This is further confirmed by the outer gas density that continually falls in a shell $1 < r_{\rm max} < 1.5 r_{\rm max}$ around Halo383\_Massive\_E2 at these early times.

\section{Correlation between the initial star formation rate and the mean dark matter density}
\label{section:lineargn}

\begin{figure}
    \centering
    \includegraphics[width=\linewidth]{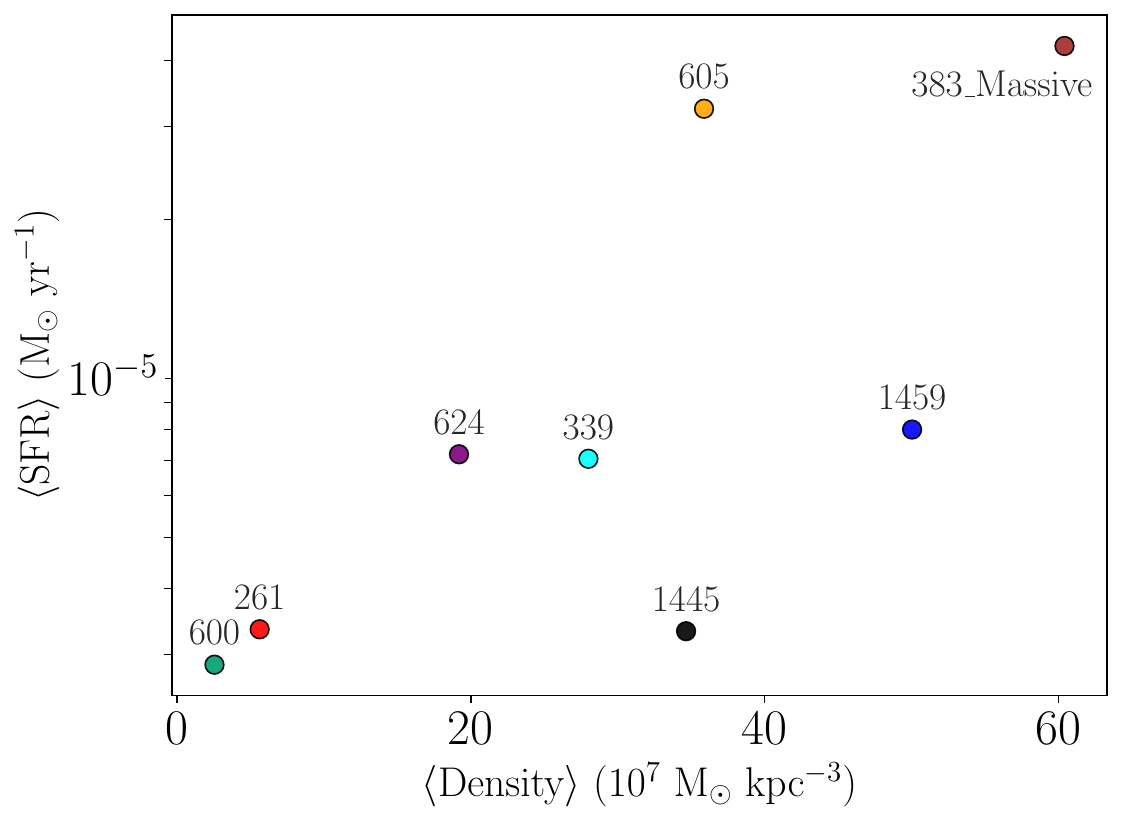}
    \caption{The correlation between the mean dark matter density within 30--150~pc of the halo (measured immediately before the onset of star formation) and the star formation rate during the first star-forming output. Each color point represents an individual halo as shown in Fig. \ref{fig:smzr_feh_time}. The trend demonstrates that higher central dark matter densities promote more efficient early star formation.}
    \label{fig:sfh.pdf}
\end{figure}

Fig.~\ref{fig:sfh.pdf} shows the correlation between the star formation rate at the first star-forming output and the mean dark matter density measured immediately prior to the onset of star formation, averaged over the radial range of 30--150~pc. Haloes with higher central dark matter densities tend to exhibit higher initial SFRs. This suggests that the dark matter density regulates the SFR and hence the metallicity of the first generation of stars, similarly to the DarkLight model in \citet{kim2026edge}.

\section{The impact of our choice of low metallicity cut}
\label{section: cut -4}

The most metal-poor star observed in a dwarf galaxy so far has a metallicity of [Fe/H] $\sim -4$ \citep{skuladottir2021zero,ji2026nearly} . This provides a natural motivation for adopting a metallicity cut at [Fe/H] $= -4$, rather than our default choice in this paper of [Fe/H] $= -7$. In this section, we examine how our choice of metallicity cut affects the previously observed tight correlation between metallicity and central density at early times.

\begin{figure}
    \centering
    \includegraphics[width=\linewidth]{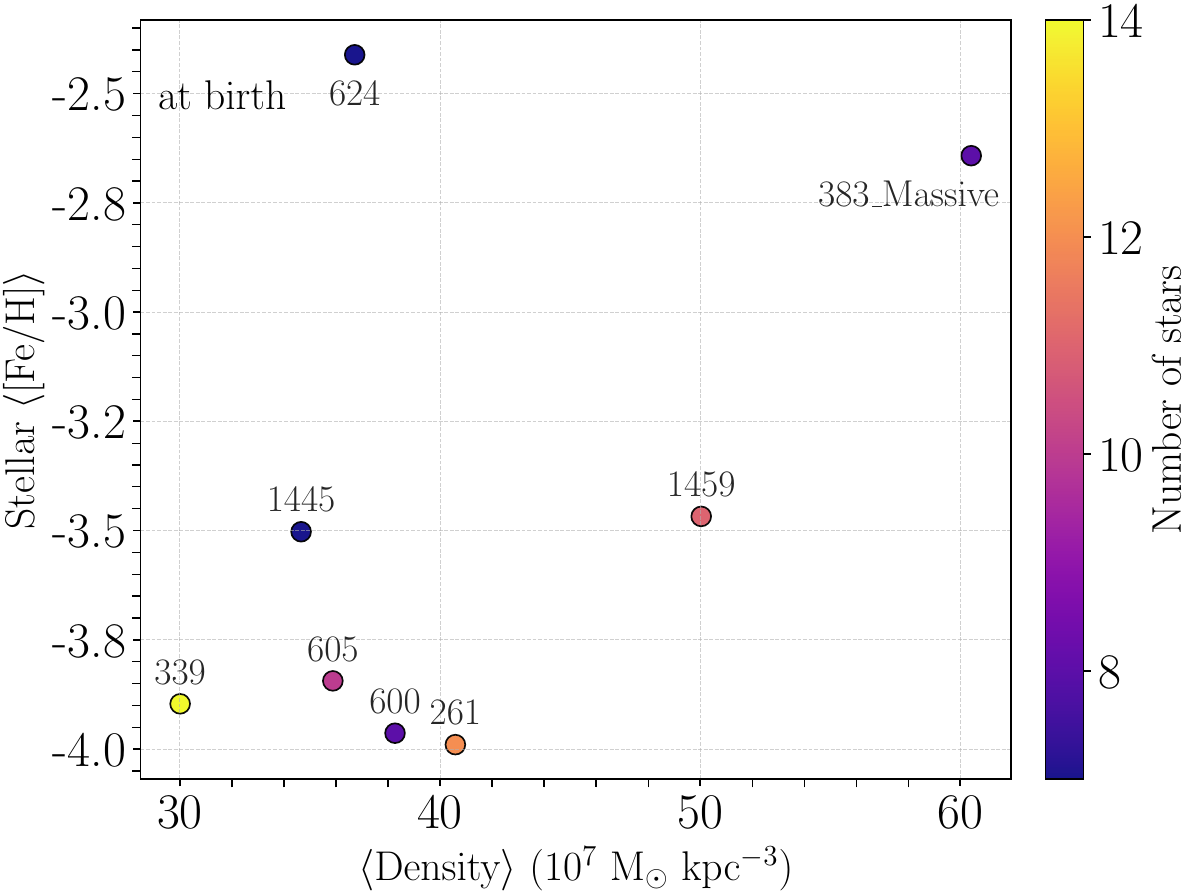}
    \caption{The mean stellar metallicity, ${\rm \langle[Fe/H]\rangle}$ as function of the mean dark matter density of EDGE2 dwarfs, averaged over a radial range of 30--150\,pc for the metallicity cut of [Fe/H] $=-4$. The colour of each data point corresponds to the total number of stars (including those below the metallicity cut), formed in the first star forming snapshot.}
    \label{fig:cut4_density_vs_feh_1.pdf}
\end{figure}

Fig. \ref{fig:cut4_density_vs_feh_1.pdf} shows the mean stellar metallicity as a function of central dark matter density, similarly to Fig. \ref{fig:c_feh_density_grid}, but applying a low metallicity cut of [Fe/H] $= -4$. As can be seen, the correlation remains but is less tight because: (i) the range in density and ${\rm \langle[Fe/H]\rangle}$ now covered by the data is much smaller; (ii) individual points will be more affected by their most recent star formation (very low metallicity stars no longer contribute to the overall mean); and (iii) to pick up star formation above our now higher [Fe/H] cut, star formation will typically have to proceed for longer allowing other processes (c.f. \S\ref{sec:smzrscat}) to induce scatter. Nonetheless, the correlation is still apparent, demonstrating that central density is indeed a key driver of stochasticity in the SMZR and that this is true independent of our chosen low metallicity cut.

\section{Comparison of simulated and observed MDFs}
\label{section:mdfs}

\begin{figure*}
    \centering
    \includegraphics[width=1\linewidth]{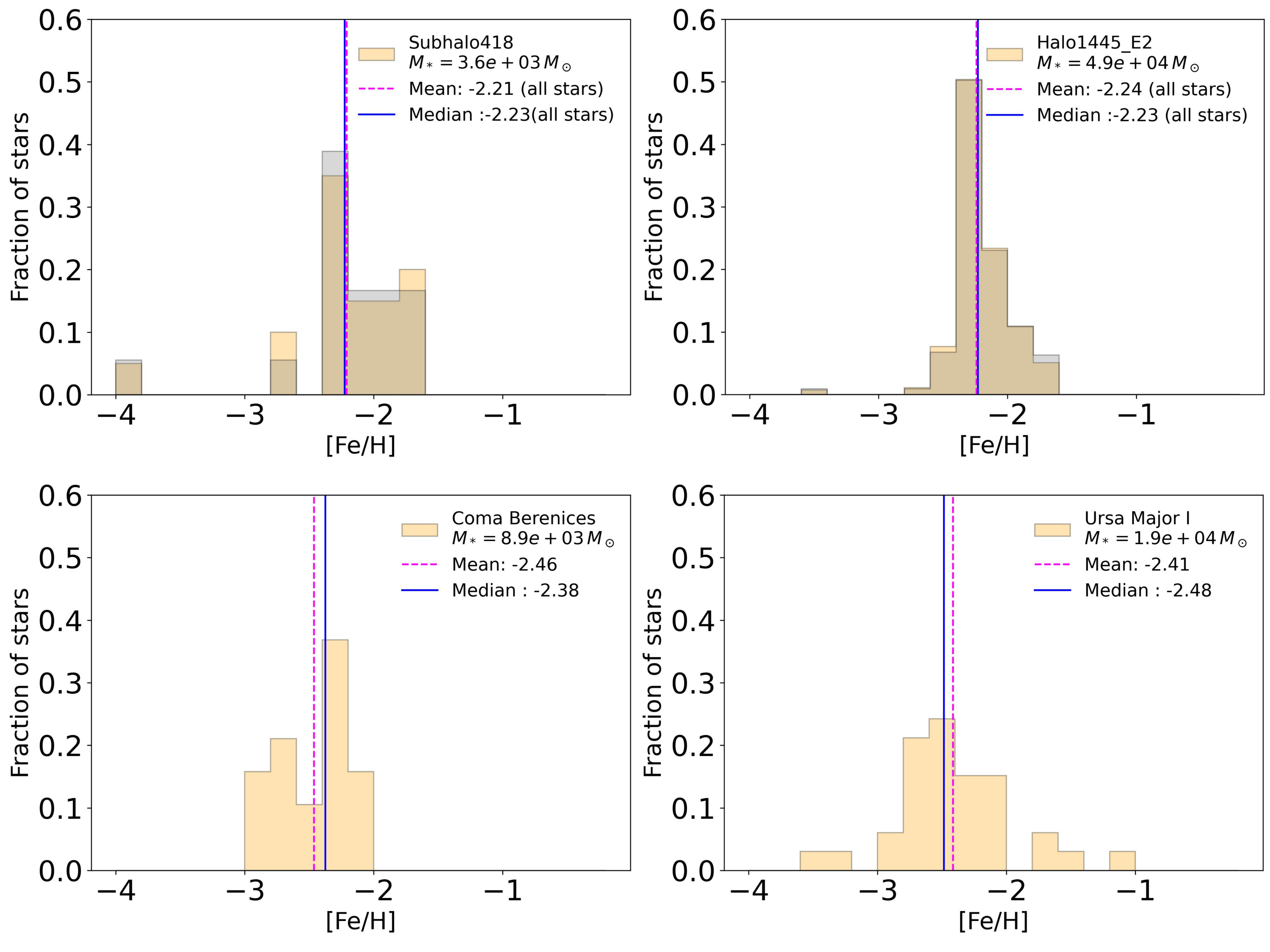}
    \caption{The MDFs of the EDGE2 galaxies give a good qualitative match to observations of nearby ultra-faint dwarfs of similar stellar mass. The figure compares the simulated MDFs (upper panel) with the observed MDFs from \citet{geha2026keck} (lower panel). For the simulations, the orange histograms show the stellar populations used in Fig.~\ref{fig:smzr_feh_time}/\ref{fig:mzr_subhalos}, while the gray histograms include all stars within $2 \,r_{\mathrm{half}}$, where $r_{\mathrm{half}}$ is the 2D half-light radius listed in Table~\ref{tab:halo_properties}. Both distributions are restricted to $-4 \leq \mathrm{[Fe/H]} \leq 0$. The dashed and solid vertical lines indicate the mass-weighted mean and median metallicities, respectively, computed from the stellar sample shown in Fig.~\ref{fig:smzr_feh_time}/\ref{fig:mzr_subhalos}. The simulated and observed MDFs use the same metallicity range and bin width for direct comparison. Observed MDFs are constructed from all spectroscopically measured member stars in \citet{geha2026keck}, with stellar masses taken from \citet{pace2024local}; the mean and median are the unweighted values of the stellar metallicities.
} 
    \label{fig:sgn_mdf.pdf}
\end{figure*}
In this section, we compare the MDFs of selected main haloes and subhaloes from our simulations with the spectroscopic MDFs of dwarf galaxies, using the spectroscopic data from \cite{geha2026keck}.
From our simulated sample, we focus on two representative examples: Halo1445\_E2 and Subhalo418. These are compared with Coma Berenices and Ursa Major I, respectively, which are UFDs in a similar halo mass range and with comparable stellar masses.
As shown in Fig.~\ref{fig:sgn_mdf.pdf}, the simulated galaxies reproduce the overall shapes of the observed MDFs over the corresponding metallicity ranges. Although the mass-weighted mean and median metallicities are calculated using all stars with $ \rm [Fe/H] >-7$, these statistics are not dominated by the small population of extremely metal-poor, low-mass stars. Instead, they remain consistent with the values expected for observed dwarf galaxies, as illustrated by the data for Coma Berenices and Ursa Major I (see also \citealt{taibi2026pristine}). This demonstrates that when the simulated and observed galaxies are compared over similar metallicity intervals, the MDFs produced by our simulations are broadly consistent with those inferred from spectroscopic observations.

\section{Sensitivity to thermochemical initialisation}
\label{app:edge2_initialisation}

Here, we quantify the impact of the thermochemical initialisation errors described in Section~\ref{subsection:Primordial enrichment}. These errors have the greatest effect during the onset of star formation, when molecular hydrogen governs gas cooling. Once metals form, metal-line cooling dominates the radiative transfer calculations, and the early overabundance of molecular hydrogen becomes unimportant. Therefore, we expect the effects of these errors to be most pronounced in the lowest-mass systems, which contain the largest fraction of stars formed at early times.

\begin{figure*}
    \centering
    \includegraphics[width=1\linewidth]{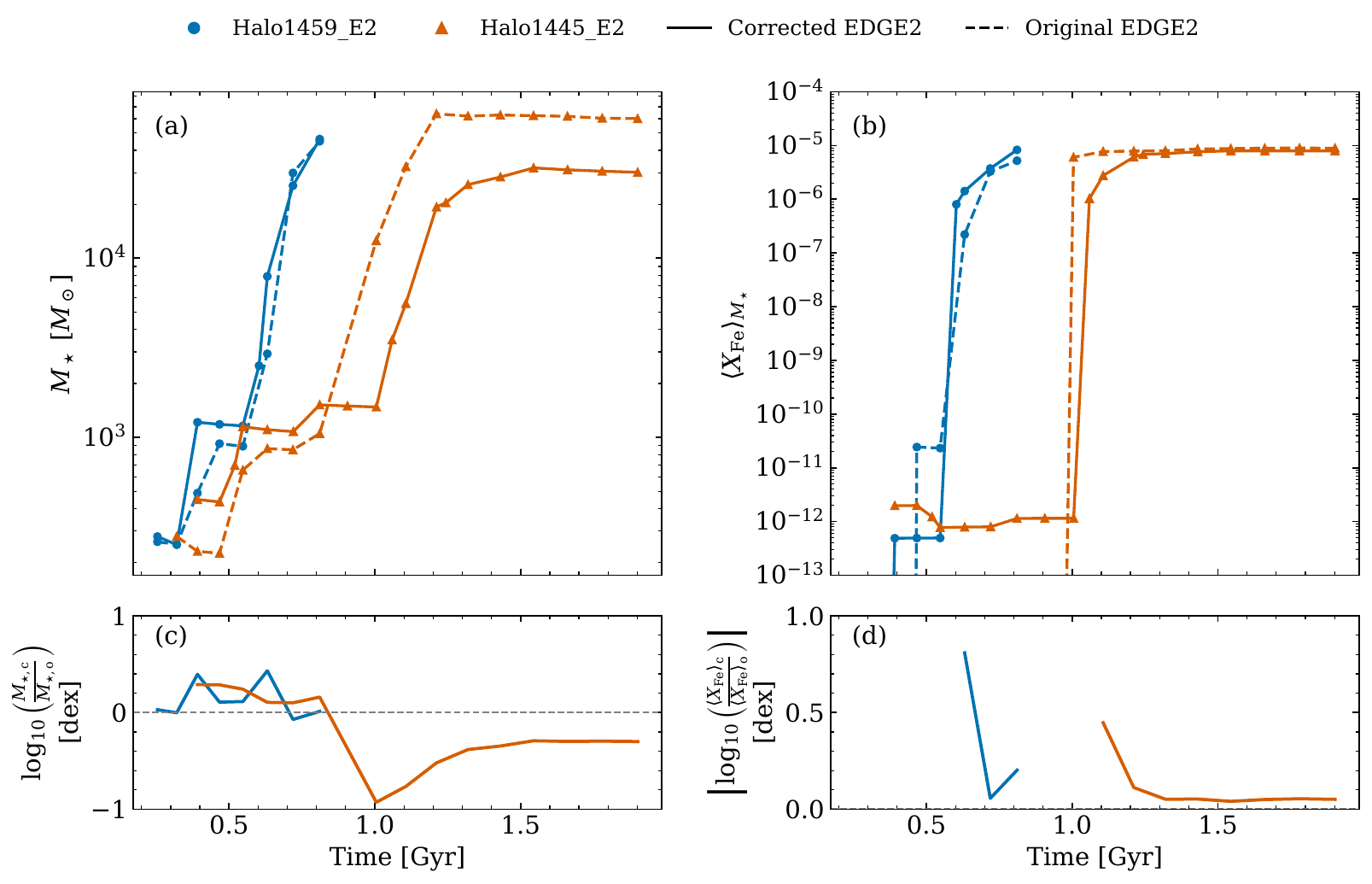}
    \caption{Despite early differences, the corrected and original EDGE2 runs of Halo1459\_E2 (blue circles) and Halo1445\_E2 (orange triangles) converge in mass-weighted mean stellar iron fraction,$(\langle X_{\rm Fe}\rangle_{M_\ast})$, while the stellar masses within $r_{200}$, $(M_\ast)$, become more similar, though Halo1445\_E2 retains an approximately factor-of-two offset at the latest epoch shown -- comparable to the run-to-run stochasticity arising from different subgrid physics choices. Corrected runs are shown as solid lines and original runs as dashed lines. {\bf Top row:} evolution of $M_\ast$ (a) and $\langle X_{\rm Fe}\rangle_{M_\ast}$ (b). {\bf Bottom row:} differences between corrected and original runs at matched times, shown as the ratio $\log_{10}\left(M_{\ast,\,c}\,/\,M_{\ast,\,o}\right)$ (c) and the absolute difference $\left|\log_{10}\left(\langle X_{\rm Fe}\rangle_{c}\,/\,\langle X_{\rm Fe}\rangle_{o}\right)\right|$ (d).
    \label{fig:Halo1459_Halo1445_mass_iron_dex_comparison.pdf}}
\end{figure*}

We compare the original and corrected runs of Halo1445\_E2 and Halo1459\_E2, the two lowest-mass main haloes in our sample. At the time of writing, the corrected simulations extend to $1.9$ and $0.8\,\mathrm{Gyr}$ respectively, covering the onset of star formation and subsequent substantial central metal enrichment. Fig.~\ref{fig:Halo1459_Halo1445_mass_iron_dex_comparison.pdf} shows the total mass and the mass-weighted mean iron mass fractions of all stars within $r_{200}$ at similar output times.
The stellar masses of the original and corrected versions of both galaxies are in good agreement at the most recent epoch for which the two sets of simulations have data. By this time, Halo1445\_E2 has been reionisation quenched so its total stellar mass will decrease until $z=0$ due to stellar evolutionary processes. The factor of two difference between the stellar masses of the Halo1445\_E2 runs is comparable to the difference we see between runs using different sub-grid physics choices \citep{10.1093/mnras/staf1058} and to the stochastic run-to-run scatter at this mass scale \citep{gray2025edge,10.1093/mnras/staf1058}. Such variations partly reflect the stochasticity of galaxy formation, where finite numerical precision and stochastic sampling can produce different outcomes from identical initial conditions \citep[e.g.][]{keller2019chaos,genel2019quantification}. 

The mass-weighted mean stellar iron mass fractions of the original and corrected runs of both galaxies are in excellent agreement. The relatively small differences between them are consistent with the stochasticity found between realisations with different random seeds in \citet{10.1093/mnras/staf1058}.
If the lower stellar masses of the corrected runs persist to $z=0$, the lowest-mass isolated dwarfs would move to lower $M_\ast$ in the SMZR at similar metallicities, i.e. further into the plateau region. This is also consistent with our key result that, at low stellar mass, stellar mass and metallicity are only weakly correlated. Therefore, we do not expect the conclusions of this paper to be affected by the thermochemical  initialisation errors.

\end{document}